\documentclass[11pt,a4paper]{article}
\usepackage[T1]{fontenc}
\usepackage{lmodern}
\usepackage{amsmath,amssymb,amsthm,mathtools,booktabs,array}
\usepackage[margin=1in]{geometry}
\usepackage{microtype,enumitem,needspace}
\usepackage{tikz}
\tikzset{
  holant diagram/.style={semithick,line cap=round,line join=round,
    every node/.style={font=\small,inner sep=2pt}},
  tensor/.style={circle,draw,thick,minimum size=8mm,inner sep=1pt},
  factor box/.style={rectangle,draw,thick,minimum size=6mm,inner sep=2pt},
  panel title/.style={font=\small,inner sep=0pt},
  state node/.style={circle,draw,fill=white,minimum size=6mm,inner sep=0pt}
}
\usepackage[font=small,labelsep=period]{caption}
\usepackage[colorlinks=true,linkcolor=blue!55!black,citecolor=blue!55!black,urlcolor=blue!55!black]{hyperref}
\hypersetup{pdftitle={A Holant* Dichotomy for Real Symmetric Signatures on Every Fixed Finite Domain},pdfauthor={Zhechen Li}}
\allowdisplaybreaks[2]
\setlist[enumerate]{itemsep=3pt,topsep=5pt}
\setlist[itemize]{itemsep=3pt,topsep=5pt}

\newcommand{\R}{\mathbb R}
\newcommand{\C}{\mathbb C}
\newcommand{\Q}{\mathbb Q}
\newcommand{\A}{\mathcal A}
\newcommand{\E}{\mathcal E}
\newcommand{\OO}{\mathcal O}
\newcommand{\FP}{\mathrm{FP}}
\DeclareMathOperator{\Span}{span}
\DeclareMathOperator{\End}{End}
\DeclareMathOperator{\GL}{GL}
\DeclareMathOperator{\Lie}{Lie}
\DeclareMathOperator{\rank}{rank}
\DeclareMathOperator{\tr}{tr}
\DeclareMathOperator{\Sym}{Sym}
\DeclareMathOperator{\diag}{diag}
\DeclareMathOperator{\Alg}{Alg}
\DeclareMathOperator{\im}{im}
\newcommand{\Hol}{\operatorname{Holant}^{*}}
\newcommand{\shP}{\#\mathrm P}
\newtheorem*{informaltheorem}{Main theorem (informal)}
\newtheorem{theorem}{Theorem}[section]
\newtheorem{lemma}[theorem]{Lemma}
\newtheorem{proposition}[theorem]{Proposition}
\newtheorem{corollary}[theorem]{Corollary}
\theoremstyle{definition}
\newtheorem{definition}[theorem]{Definition}
\theoremstyle{remark}

\numberwithin{equation}{section}

\newcommand{\affiliation}[1]{\IfBlankTF{#1}{}{\\{\normalsize #1}}}
\newcommand{\email}[1]{\IfBlankTF{#1}{}{\\{\small\href{mailto:#1}{\nolinkurl{#1}}}}}
\title{A Holant$^*$ Dichotomy for Real Symmetric Signatures on Every Fixed Finite Domain}
\author{%
  Zhechen Li%
  \affiliation{Ant Group, Beijing, China}%
  \email{lizhechen@pku.edu.cn}%
}
\date{}

\begin{document}
\maketitle
\begin{abstract}
We prove a dichotomy for $\Hol(\mathcal F)$ on every fixed finite domain, where $\mathcal F$ is any family of real-valued symmetric signatures of arbitrary arities. Our tractability criterion has three parts. Each signature of arity at least three must admit a unitary tensor decomposition. Along every path of binary signatures, the interaction matrix between the summands at its endpoints must have rank one on each nontrivial component of its support graph. The support relations of all these matrices must jointly satisfy the balance condition for counting constraint satisfaction problems with nonnegative rational unary weights.

For exact evaluation we fix a finitely generated subfield of $\R$ with a prescribed representation. If all three conditions hold, a single polynomial-time algorithm evaluates every instance over this field, even for infinite $\mathcal F$. Otherwise a finite subfamily together with finitely many real algebraic unaries already yields $\shP$-hardness. For finite families, the criterion is decidable.

For a single ternary signature, the tractable cases are precisely orthogonal sums of cubes on lines and harmonic cubics on planes. The dichotomy holds even on planar multigraphs and settles the four-color conjecture of Liu, Fan and Cai~(2025).
\end{abstract}

\section{Introduction}
\label{sec:introduction}

A proper edge coloring assigns distinct colors to the edges incident at each vertex. To count such colorings, assign weight one to a vertex if its incident colors are distinct and weight zero otherwise. Multiply the vertex weights and sum over all edge colorings. Replacing the local test at each vertex by an arbitrary weight function gives a Holant problem. We call these functions \emph{signatures}. In $\Hol(\mathcal F)$ we allow the signatures in $\mathcal F$ together with all unary signatures.

For which families $\mathcal F$ can we compute $\Hol(\mathcal F)$ in polynomial time? On the Boolean domain, Cai, Lu and Xia proved a dichotomy first for symmetric signatures~\cite{CLXsymstoc,CLXsym} and then for arbitrary signatures~\cite{CLX,CaiLuXia2020}. Symmetry here refers to permutations of the arguments. A different symmetry arises from permuting the colors. On domains of size at least three, Cai, Guo and Williams classified $\operatorname{Holant}(\{F\})$ for a single complex-valued symmetric ternary signature $F$ that is invariant under all color permutations~\cite{CGWfocs,CaiGuoWilliams2016}.

On three colors, Cai, Lu and Xia obtained a $\Hol$ dichotomy for a single complex-valued symmetric ternary signature~\cite{CLX3soda,CLX3}. Cai and Ihm classified arbitrary families of real-valued symmetric signatures of all arities~\cite{CaiIhm2025}. Their geometric approach tracks how paths of binary signatures act on the vectors in a tensor decomposition. They subsequently used group actions and the spin representation to obtain the complex-valued dichotomy on the same domain~\cite{CIcomplex}.

What changes when we allow more colors? Already on four colors, a family can be hard even when every pair is tractable. Label the colors $00,01,10,11$. On triples of colors, let $E$ test equality, $G$ equality of the first bits and $H$ equality of the second bits. Each pair is tractable. Join $G$ and $H$ to two legs of $E$ and attach the unary $(1,1,1,0)$ to the third. The bits specified by $G$ and $H$ determine the color at $E$, and the unary forbids precisely the pair $(1,1)$. Appendix~\ref{app:four-examples} uses this construction to reduce counting independent sets in bipartite graphs to $\Hol(\{E,G,H\})$.

\subsection{Our contribution}
\label{sec:contribution}

We extend the real-valued dichotomy of Cai and Ihm to every fixed domain size $d$. The same rank condition governs individual paths and systems of constraints built from these paths. We call a matrix \emph{block-rank-one} if any two rows with a nonzero entry in a common column are proportional.

For exact evaluation we fix a finitely generated subfield of $\R$ with the representation described in Section~\ref{sec:model}.

\begin{informaltheorem}
Let $\mathcal F$ be any family of real-valued symmetric signatures on $d$ colors. Apply the following three tests to each finite subfamily.
\begin{enumerate}
\item \emph{Decompositions.} Each nonzero signature $F$ of arity $k\ge3$ has a decomposition $F=\sum_i a_i u_i^{\otimes k}$ into tensor powers, with nonzero coefficients $a_i\in\C$ and vectors $u_i\in\C^d$ orthonormal for the Hermitian inner product. Call each index $i$ a state of $F$.

\item \emph{Paths.} Join two such signatures, possibly equal, by a path whose internal vertices carry binary signatures. Let $B$ be the product of their matrices in path order. For a direct edge take $B=I_d$, the identity matrix. If the endpoint states $i,j$ have vectors $u_i,v_j$, the interaction matrix $(u_i^{\mathsf T}Bv_j)_{i,j}$ must be block-rank-one for every path.

\item \emph{Balance.} Each path allows exactly the state pairs with nonzero interaction. Form any system of these constraints, with each variable ranging over the states of one signature. Assign a nonnegative rational weight to each state at each variable. Partition the variables into lists $x,y,z$. For fixed assignments to $x$ and $y$, sum the products of weights over all satisfying completions on $z$. The matrix of these sums, with rows indexed by assignments to $x$ and columns by assignments to $y$, must be block-rank-one for every choice of weights and partition.
\end{enumerate}
If every finite subfamily passes all three tests, then a single polynomial-time algorithm evaluates all instances of $\Hol(\mathcal F)$ over the fixed field. Otherwise $\operatorname{Holant}(\mathcal F_0\cup\mathcal U_0)$ is $\shP$-hard for some finite $\mathcal F_0\subseteq\mathcal F$ and some finite set $\mathcal U_0$ of real algebraic unaries. For finite $\mathcal F$ the tests are decidable.
\end{informaltheorem}

In the four-color example, a state of $E$ is a color and a state of $G$ or $H$ is a bit. The edges from $E$ to $G$ and $H$ each read one bit and pass the path test. Give the colors weights $1,1,1,0$ and each bit value weight one. Summing over the color gives $\left(\begin{smallmatrix}1&1\\1&0\end{smallmatrix}\right)$ on the two bits, as in Figure~\ref{fig:family-tests}(c). The two rows overlap in the first column and are linearly independent, so balance fails.

For a single ternary signature $F$, the criterion has a geometric description. In suitable orthonormal coordinates, the tractable cubics $F(x,x,x)$ are sums of terms of the form $a r^3$ and $b(s^3-3st^2)$ on disjoint sets of coordinates. Hardness outside this class holds even on planar multigraphs. On four colors this settles the conjecture of Liu, Fan and Cai, who proved the dichotomy for $\{0,1\}$-valued signatures~\cite{LFCcocoa,LiuFanCai2025}. Table~\ref{tab:dichotomies} puts the result in context.

\begin{center}
\begin{minipage}{\linewidth}
\captionsetup{type=table,position=top}
\caption{Selected symmetric $\Hol$ classifications.}
\label{tab:dichotomies}
\centering\small
\begin{tabular*}{\linewidth}{@{\extracolsep{\fill}}lcll@{}}
\toprule
Work & Domain & Signatures & Weights \\
\midrule
Cai, Lu and Xia~\cite{CLX3soda,CLX3} & $3$ & One ternary & Complex \\
Cai and Ihm~\cite{CaiIhm2025} & $3$ & Any set, arbitrary arities & Real \\
Cai and Ihm~\cite{CIcomplex} & $3$ & Any set, arbitrary arities & Complex \\
Liu, Fan and Cai~\cite{LFCcocoa,LiuFanCai2025} & $4$ & One ternary & $\{0,1\}$ \\
\textbf{This work} & Any fixed $d$ & Any set, arbitrary arities & Real \\
\bottomrule
\end{tabular*}
\end{minipage}
\end{center}

\Needspace{9\baselineskip}
\subsection{Proof overview}

Suppose the decomposition and path tests hold. Expanding the tensors gives a sum over states. On each support block the path interaction factors into two unary weights. Absorbing them at the endpoints leaves a counting constraint satisfaction problem (CSP) on the states. The dichotomy of Cai, Chen and Lu~\cite{CCLnonnegccc,CCLnonneg} applies to nonnegative weights. We test balance with one unary taking distinct prime values and use interpolation to handle the complex weights arising from the expansion.

How can we test all paths? A polynomial of degree four in the entries of the path product $B$ detects a rank violation. Polynomials of degree at most $2d$ select the supports needed for balance, up to unary restrictions. For an infinite family we use exterior powers to select at most $2^d-1$ representative decompositions. Contractions against their vectors recover the states of each input tensor from its table.

For hardness we start with algebraic signatures. If only balance fails, we simulate a hard counting CSP by forcing all occurrences of a variable to agree on a state. If a path fails the rank test, the same gadgets simulate a hard Boolean problem. To handle higher arities, we pin all but three arguments. If every resulting cubic admits a unitary decomposition and every pair passes the direct edge test, we show that the decompositions lift to the original tensor.

The main algebraic difficulty arises for one ternary signature $F$. Suppose its restriction to a plane with basis matrix $R\in\R^{d\times2}$ gives a hard Boolean signature. On an edge joining two restricted tensors, the two copies of $R$ contract to $RR^{\mathsf T}$. How can we simulate this binary matrix?

Our interpolation uses a group of invertible matrices. Pinning one leg of $F$ by a unary $x$ gives a matrix $A_x$ called a \emph{slice}. All slices can be singular even if $x\mapsto A_x$ is injective, as in this multiple of the Perazzo cubic on five colors~\cite[Section~6]{BFP2023}.
\begin{align*}
 F(x,x,x)=3as^2+6bst+3ct^2,~~ x=(a,b,c,s,t).
\end{align*}
The entries of $A_x$ at $(4,4),(4,5),(5,5),(1,4),(3,5)$ are $a,b,c,s,t$, respectively. The first three rows vanish outside the last two columns, so every nonempty product of slices is singular.

For a general $F$, restrict to the orthogonal complement of the kernel of $x\mapsto A_x$. Pin two adjacent vertices of a four-cycle by $u,v$ to obtain $K(u,v)$ as in Figure~\ref{fig:fourcycle}. Choose $u$ to maximize $\rank A_u$ and put $H=K(u,u)$. Writing $\|\cdot\|_{\mathrm F}$ for the Frobenius norm, we obtain
\begin{align*}
 z^{\mathsf T}Hz=\|A_uA_z\|_{\mathrm F}^{\,2}.
\end{align*}
If $A_uA_z=0$, symmetry forces $A_z$ to be supported on $\ker A_u$. If $A_z\ne0$, then $A_{u+z}=A_u+A_z$ has larger rank than $A_u$. Hence $A_z=0$ and $z=0$. Thus $H$ is positive definite.

Let $\E$ be the real algebra generated by the identity and the products $A_xA_y$. For algebraic $F$, chains of four-cycles with finitely many rational pins suffice to interpolate any fixed algebraic matrix in the complexification $\E_\C$. The key is to show that the invertible $K(u,v)$ generate a Zariski-dense subgroup of the unit group of $\E_\C$. Zhou also studies binary gadget groups for Boolean Holant problems~\cite{ZhouC2}.

Fixing one pin and normalizing by $H$ gives a commutative multiplication with a unit. The left multiplications and their squares lie in the Lie algebra of the closure and yield a nonzero second prolongation on each irreducible summand. The classification of Cartan, Kobayashi and Nagano~\cite{FuHwang2012,KobayashiNagano1964} leaves four possibilities. The unit and commutativity force the full general linear Lie algebra. We then show that the summands can vary independently.

We apply interpolation on each irreducible real summand outside the tractable class. If $\E$ acts as the full matrix algebra, we simulate $RR^{\mathsf T}$ for a suitable plane restriction. Otherwise $\E$ is the centralizer of a complex structure. Restricting a complex cubic to a complex plane then gives a real signature on four colors. Both cases yield planar hardness.

Finally, we transfer hardness to real weights by specializing the signature entries to algebraic values while preserving all polynomial relations over the real algebraic numbers.

\section{Preliminaries and main results}
\label{sec:preliminaries}

\subsection{Counting problems and exact evaluation}
\label{sec:model}

Write $[n]=\{1,\ldots,n\}$ and fix the domain $D=[d]$. A \emph{signature} of arity $k$ is a function $f\colon D^k\to\R$. A \emph{signature grid} $\Omega$ is a finite undirected graph with an ordering of the incidences at each vertex. We allow loops and parallel edges, counting a loop twice at its vertex. Each vertex $v$ carries a signature $f_v$ of arity $\deg(v)$. For an edge labeling $\sigma\colon E(\Omega)\to D$, let $\sigma_v$ be the ordered tuple of colors incident at $v$. The partition function is
\begin{align*}
Z(\Omega)=\sum_{\sigma\in D^{E(\Omega)}}\prod_{v\in V(\Omega)}f_v(\sigma_v).
\end{align*}
In $\operatorname{Holant}(\mathcal F)$ every vertex carries a signature from $\mathcal F$. In $\Hol(\mathcal F)$ we also allow all real unary signatures. We write $\Hol(F)$ and $\Hol(F,G)$ for $\Hol(\{F\})$ and $\Hol(\{F,G\})$. A subscript $K$ restricts all input tables, including the unaries, to the field $K$. Some reductions use complex algebraic signatures in the source or intermediate problems. The final oracle queries use only real signatures. We write $\FP$ for the class of functions computable in polynomial bit time. All reductions are polynomial-time Turing reductions, denoted by $\le_T^p$.

A \emph{gadget} is a signature grid with dangling half-edges, called \emph{ports}. Summing over the internal edge colors gives the signature realized at the ports. Attaching a unary to a port is called \emph{pinning} the port. We identify unary signatures with column vectors and binary signatures with matrices. A path with unary endpoints $x,y$ and internal binary signatures $B_1,\ldots,B_\ell$ in order has value $x^{\mathsf T}B_1\cdots B_\ell y$. A cycle of binary vertices contributes the trace of the matrix product. An isolated nullary vertex contributes its scalar.

\paragraph{Exact field presentation.}
A symmetric signature of arity $k$ is given by a table with one entry for each tuple of $d$ color multiplicities summing to $k$. To measure the bit complexity of evaluation, we adapt the convention of Cai, Maran and Young for fixed real weights~\cite[Appendix~A]{CMYreal} to tables supplied as input.

Fix a finitely generated field $K\subseteq\R$ with transcendence basis $t=(t_1,\ldots,t_r)$ over $\Q$. A \emph{presentation} specifies $t$, a basis of $K$ over $\Q(t)$ containing $1$, and the multiplication table in this basis. We call $K$ with these data a \emph{presented field}. We encode each input and output value by its coordinates in $\Q(t)$. Each coordinate is a reduced fraction of polynomials whose integer coefficients are listed in binary in dense tables. We cancel the common integer content and choose the sign so that the leading coefficient of the denominator in lexicographic order is positive. We encode zero as $0/1$. Both degrees and coefficient lengths count toward the input size. For $r=0$, $K$ is a real number field.

Every finite tuple of real numbers generates a field with such a presentation. The algorithm can depend on $d$, on the family $\mathcal F$ and on the presentation of $K$. For these fixed data it must run in polynomial bit time on every allowed grid over $K$, even when the unary tables differ at every vertex.

For each hardness reduction we fix a presented field containing all entries used in the oracle queries. A \emph{finite unary witness} is a finite set of unaries that, together with the specified signatures, suffices for $\shP$-hardness.

We first prove the reductions for real algebraic signatures. Section~\ref{sec:realweights} extends them to arbitrary real signatures and gives the bit bounds for evaluation in the prescribed presentation.

\subsection{The family criterion}\label{sec:family-criterion}

The three conditions in Section~\ref{sec:contribution} quantify over paths of unbounded length and arbitrary unary weights. We first reduce them to finite tests for a finite family $\mathcal F$.

When $d=1$, all three conditions hold and evaluation reduces to multiplication. Suppose $d\ge2$. In testing $\mathcal F$ we discard zero signatures and scalars, since a zero signature forces the answer to be zero and a scalar contributes a constant factor. If all remaining signatures have arity at most two, the family passes and we evaluate paths and cycles directly.

Let $V=\R^d$ with its standard inner product and basis $e_1,\ldots,e_d$. We identify a symmetric signature of arity $k$ with a tensor in $\Sym^k(V)$, the space of symmetric tensors of order $k$, and with the corresponding multilinear form. The tensor power $u^{\otimes k}$ represents the form $(x_1,\ldots,x_k)\mapsto\prod_{j=1}^k u^{\mathsf T}x_j$. For a linear map $T$, the map $T^{\otimes k}$ applies $T$ to each leg. We extend the multilinear forms to complex arguments by linearity in each argument.

Following Boralevi et al.~\cite{BDHR}, we call a symmetric tensor $H$ of order $k\ge3$ \emph{unitarily decomposable} if
\begin{align*}
H=\sum_{i\in I_H} h_i u_i^{\otimes k},~~ h_i\ne0,~~ u_i^*u_j=\delta_{ij}.
\end{align*}
Here $h_i\in\C$, $u_i\in\C^d$, and $*$ denotes conjugate transpose. We call the matrix $U_H$ with columns $u_i$ a \emph{frame} of $H$ and the indices $i\in I_H$ its \emph{states}. For real $H$ we choose a \emph{conjugation-compatible} frame, meaning that an involution $i\mapsto\bar i$ of $I_H$ satisfies $u_{\bar i}=\overline{u_i}$ and $h_{\bar i}=\overline{h_i}$. Section~\ref{sec:compat} proves that such a frame exists and can be chosen algebraic for algebraic input. The zero tensor has the empty frame.

\begin{figure}[htbp]
\centering
\begin{tikzpicture}[holant diagram]
  \begin{scope}[xshift=-5.65cm]
    \node[tensor] (t) at (-1.57,0) {$H$};
    \foreach \y in {-.7,0,.7} \draw (t)--(-.74,\y);
    \node at (.08,0) {$\displaystyle =\sum_i h_i$};
    \foreach \y in {-.75,0,.75} {
      \node[factor box] (v) at (1.15,\y) {$u_i$};
      \draw (v)--(1.98,\y);
    }
    \node[panel title] at (0,-1.88) {(a) Decomposition};
  \end{scope}
  \begin{scope}[xshift=-.86cm]
    \node[tensor] (l) at (-1.55,0) {$H$};
    \node[tensor] (r) at ( 1.55,0) {$G$};
    \node[factor box] (b1) at (-.52,0) {$B_1$};
    \node[factor box] (b2) at ( .52,0) {$B_2$};
    \draw (l)--(b1)--(b2)--(r);
    \foreach \y in {-.62,.62} {
      \draw (l)--(-2.15,\y) (r)--(2.15,\y);
    }
    \node at (-1.55,.87) {$i$};
    \node at ( 1.55,.87) {$j$};
    \node at (0,-.97) {$u_i^{\mathsf T} B_1 B_2 v_j$};
    \node[panel title] at (0,-1.88) {(b) Path interaction};
  \end{scope}
  \begin{scope}[xshift=4.88cm]
    \foreach \x/\s in {-2.3/G,-1.14/E,.02/H} \node at (\x,1.62) {$\s$};
    \foreach \i/\y in {0/.62,1/-.62} {
      \node[state node] (g\i) at (-2.3,\y) {$\i$};
      \node[state node] (h\i) at ( .02,\y) {$\i$};
    }
    \foreach \s/\y in {00/1.08,01/.36,10/-.36}
      \node[state node] (e\s) at (-1.14,\y) {$\s$};
    \node[state node,dashed] (e11) at (-1.14,-1.08) {$11$};
    \draw (g0)--(e00)--(h0) (g0)--(e01)--(h1) (g1)--(e10)--(h0);
    \draw[dashed] (g1)--(e11)--(h1);
    \draw[->,thick] (.50,0)--(1.38,0);
    \node at (2.26,0) {$\begin{pmatrix}1&1\\1&0\end{pmatrix}$};
    \node[panel title] at (.10,-1.88) {(c) Failure of balance};
  \end{scope}
\end{tikzpicture}
\caption{One state supplies the three vectors in (a). Two states determine the path weight in (b). Edges in (c) mark allowed pairs. State $11$ (dashed) has weight zero and all others have weight one. Summing over $E$ gives two overlapping, linearly independent rows.}
\label{fig:family-tests}
\end{figure}
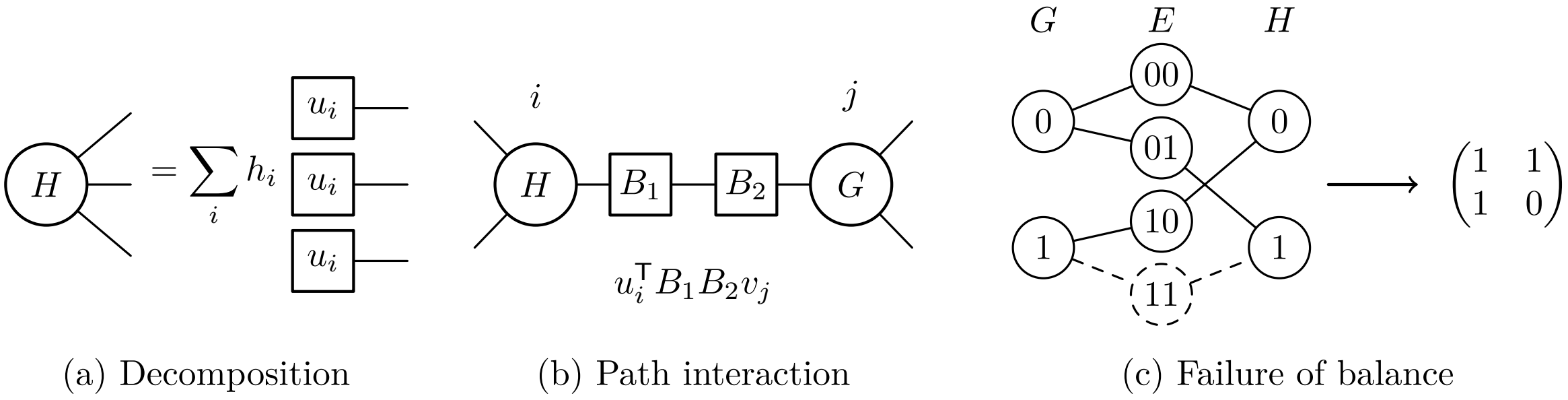

Join $H$ and $G$ by a path with binary signatures at its internal vertices. Let $B$ be their product in order from $H$ to $G$, with $B=I_d$ for a direct edge. Write $v_j$ for column $j$ of $U_G$. Expanding both tensors gives the interaction matrix $U_H^{\mathsf T}B U_G$. Its $(i,j)$ entry $u_i^{\mathsf T}Bv_j$ is the path weight for endpoint states $i,j$, as in Figure~\ref{fig:family-tests}(b).

The \emph{support} of a matrix $M$ is $\operatorname{supp}M=\{(i,j):M_{ij}\ne0\}$. Its \emph{support graph} is the bipartite graph on rows and columns with this edge set. A row or column is \emph{active} if it contains a nonzero entry. By the row condition in Section~\ref{sec:contribution}, $M$ is block-rank-one precisely when the submatrix on each connected component containing an edge has rank one. Each such component is a full rectangle, called a \emph{support block}. Factoring its entries into row and column weights and absorbing these weights at the endpoints leaves only the support relation. We denote the indicator of a relation $R$ by $\mathbf 1_R$.

To describe the joint condition on the support relations, let $\Gamma$ be a finite \emph{constraint language}, a set of functions on a common finite domain. An instance of $\#\mathrm{CSP}(\Gamma)$ is a multiset of applications of these functions to tuples of variables. We allow repeated variables within a tuple and repeated constraints on the same tuple. The value is the sum, over all assignments, of the product of the constraint values.

We use the balance condition of Cai, Chen and Lu~\cite{CCLnonnegccc,CCLnonneg}. Partition the variables of an instance into three lists $x,y,z$. Summing the product of the constraints over assignments to $z$ gives a \emph{marginal matrix} $M(x,y)$ with rows indexed by assignments to $x$ and columns by assignments to $y$. The language is \emph{balanced} if every such matrix is block-rank-one. For nonnegative rational weights, balance is decidable. Section~\ref{sec:balance} explains how the decision procedure applies to these marginals.

For a finite family, two observations lead to a decision procedure. It suffices to test a bounded list of paths selected by linear algebra. A single unary function taking distinct prime values suffices to test balance for all nonnegative rational unary weights.

\begin{enumerate}
\item \emph{Decompositions.} Require every $H\in\mathcal F$ of arity at least three to admit a unitary decomposition. Choose a conjugation-compatible frame for each $H$. Regard the state sets $I_H$ as disjoint and call $I_H$ the \emph{sort} of $H$.
\item \emph{Paths.} We call the binary signatures in $\mathcal F$ \emph{generators} and an ordered list of generators a \emph{word}. For its matrix product $B$, let $v(B)$ list all monomials of total degree at most $2d$ in the entries of $B$, including the constant. Start with the empty word, whose product is $I_d$. Process the retained words in order of length, extending each on the right by every binary generator. Retain an extension with product $B$ exactly when $v(B)$ lies outside the span of the vectors already retained.

For every retained product $B$ and every ordered pair $H,G$ of signatures of arity at least three, including $H=G$, require $U_H^{\mathsf T}B U_G$ to be block-rank-one. Record its support as a relation on $I_H\times I_G$.
\item \emph{Balance.} On the disjoint union $D_\Gamma$ of the sorts, form the language $\Gamma$ consisting of the indicators of the recorded relations, the unary indicators of the sorts and one unary function $\pi$ taking distinct prime values on the states. Require $\Gamma$ to be balanced. An instance can use any number of copies of $\pi$ at a variable.
\end{enumerate}

To recover the formulation in Section~\ref{sec:contribution}, use the sort indicators to specify the states available at each variable. Lemma~\ref{fam:prime} allows arbitrary nonnegative rational unary weights in place of $\pi$. By Lemma~\ref{fam:words}, every nonzero path interaction has the same support as some retained interaction on the active rows and columns of the original matrix. Two unary indicators enforce these restrictions.

\Needspace{7\baselineskip}
\begin{theorem}[Dichotomy for arbitrary signature families]\label{fam:infinite}
Let $\mathcal F$ be any set of real symmetric signatures on $[d]$. If every finite subfamily passes the decomposition, path and balance tests, then for each fixed presented field $K$ there is a polynomial-time algorithm for $\Hol_K(\mathcal F)$ uniform over the input tables. Otherwise $\operatorname{Holant}(\mathcal F_0\cup\mathcal U_0)$ is $\shP$-hard for some finite $\mathcal F_0\subseteq\mathcal F$ and some finite set $\mathcal U_0$ of real algebraic unaries.
\end{theorem}

For infinite $\mathcal F$, the algorithm must work uniformly over all finite subfamilies. Section~\ref{fam:unbounded} shows how to recover the states of each input signature from at most $2^d-1$ representative frames fixed for $\mathcal F$. Lemma~\ref{fam:representatives} shows that the choice of representatives does not affect the criterion. For finite families we also obtain decidability.

\begin{theorem}[Finite signature families]\label{fam:finite}
Let $\mathcal F$ be a finite family of real symmetric signatures on $[d]$. The three tests are decidable from the tables in a prescribed field presentation. If $\mathcal F$ passes all three, then $\Hol_K(\mathcal F)\in\FP$ for each fixed presented field $K$. Otherwise $\operatorname{Holant}(\mathcal F\cup\mathcal U_0)$ is $\shP$-hard for some finite set $\mathcal U_0$ of real algebraic unaries.
\end{theorem}

\subsection{A single ternary signature}

The proof of the family dichotomy starts with a single ternary signature. In this case the decomposition condition alone suffices, and we obtain both a direct matrix test and hardness on planar multigraphs outside the tractable class.

For $F\in\Sym^3(V)$ let $p_F(x)=F(x,x,x)$ and define the slice $A_x$ by
\begin{align}
\langle A_xy,z\rangle=F(x,y,z).
\label{eq:slices}
\end{align}
We write $[A,B]=AB-BA$ and denote the identity by $I$. The norm $\|\cdot\|$ on vectors is Euclidean over $\R$ and Hermitian over $\C$.

Let $\mathcal C_d$ consist of the tensors whose cubic, after a real orthogonal change of coordinates, has the form
\begin{align}
p_F=\sum_{a=1}^r\alpha_a t_a^3
 +\sum_{b=1}^s\beta_b(x_b^3-3x_by_b^2),~~r+2s\le d.
\label{eq:tractable-class}
\end{align}
Here $\alpha_a,\beta_b\in\R$, and the remaining coordinates do not occur. We call the two types of summands \emph{line blocks} and \emph{harmonic plane blocks}, respectively.

\Needspace{10\baselineskip}
\begin{theorem}[Single ternary signature]
\label{thm:main}
Let $F$ be a real symmetric ternary tensor on $\R^d$.
\begin{enumerate}
\item If $F\in\mathcal C_d$, then $\Hol_K(F)\in\FP$ for every fixed presented field $K$ containing the entries of $F$.
\item If $F\notin\mathcal C_d$, there is a finite set $\mathcal U_F$ of real algebraic unaries such that $\operatorname{Holant}(\{F\}\cup\mathcal U_F)$ is $\shP$-hard even on planar multigraphs. The reduction uses a fixed presented field containing the entries of $F$ and of $\mathcal U_F$.
\end{enumerate}
Membership in $\mathcal C_d$ is equivalent to $[A_x^2,A_y^2]=0$ for all $x,y$, and also to $[A_x,A_y^2]=0$ for all $x,y$.
\end{theorem}

Appendix~\ref{app:recognition} proves the two matrix characterizations. We give the evaluation algorithm in Section~\ref{sec:tractability} and the hardness proof in Section~\ref{sec:interpolation}, first for algebraic weights. Section~\ref{sec:realweights} extends both arguments to arbitrary real weights in the stated model.

\subsection{Tensor operations and orthogonal splitting}

An edge contracts two indices by the bilinear form $x^{\mathsf T}y$, even over $\C$. Orthogonality refers to the Hermitian inner product $x^*y$. Thus the edge interaction of two frames $U_H,U_G$ is $U_H^{\mathsf T}U_G$, and their cross-Gram matrix is $U_H^*U_G$.

Joining two ordered binary signatures multiplies their matrices in the order of the exposed ports. Reversing the ports transposes the matrix. Pinning one leg of $F$ by $x$ realizes the slice $A_x$ in~\eqref{eq:slices}. Total symmetry gives
\begin{align}
A_x=A_x^{\mathsf T},
~~
A_xy=A_yx.
\label{eq:slice-symmetry}
\end{align}
Both identities hold for complex arguments by multilinearity.

For a real matrix $R\colon\R^r\to\R^d$, the restriction $(R^{\mathsf T})^{\otimes3}F$ has cubic $p_F(Rz)$. We use the same convention for complex matrices. Scaling a tensor by a fixed nonzero algebraic constant preserves hardness, since it multiplies the value by a known power of the constant.

\begin{lemma}
\label{lem:orthogonal-split}
If $W\subseteq V$ is invariant under every slice $A_x$, then $F=F_W\oplus F_{W^\perp}$, where $F_W$ and $F_{W^\perp}$ denote the restrictions to the two subspaces. If $W$ has an algebraic orthonormal basis, the $\Hol$ problem for either positive-dimensional summand reduces to $\Hol(F)$ over a fixed presented field containing the entries and the basis coordinates. The reduction preserves planarity and the existence of a finite unary witness.
\end{lemma}

\begin{proof}
Every $A_x$ is symmetric, so $W^\perp$ is also invariant. If $u\in W$ and $v\in W^\perp$, then $A_uv\in W^\perp$ and $A_vu\in W$. Equation~\eqref{eq:slice-symmetry} gives $A_uv=A_vu=0$. Symmetry of $F$ therefore eliminates all mixed tensor entries, proving the direct sum.

Put $r=\dim W$. We give the reduction for $F_W$, since the same argument applies to $F_{W^\perp}$. Extend an algebraic orthonormal basis $w_1,\ldots,w_r$ of $W$ to one of $V$. An orthogonal change of basis preserves the bilinear form, so we can expand each edge contraction in this basis. In a connected instance over $F_W$ with a unary vertex, extend every unary by zero on $W^\perp$. In a nonzero term, every edge incident to a unary carries a basis vector in $W$. Since mixed entries vanish, the same holds throughout the component. Replacing $F_W$ by $F$ therefore preserves the value.

In a component without unaries, cut one edge and insert the same pin $w_j$ at both ends. Sum the resulting values for $j=1,\ldots,r$. The orthogonal projection $P_W=\sum_j w_jw_j^{\mathsf T}$ restores the edge contraction within $W$, and each resulting connected piece contains a pin that forces it into $W$. We use at most $r\le d$ oracle queries per component and multiply the component values. We evaluate edges joining two unaries directly. Cutting an edge and adding two leaves along it preserves a planar embedding. If the original unary set is finite, only its images and the finitely many basis vectors are needed.
\end{proof}

For real algebraic $F$, all decompositions used here can be chosen over the real algebraic numbers. For example, an invariant subspace of dimension $r$ is specified by an orthogonal projection $P$ satisfying
\begin{align*}
P=P^{\mathsf T}=P^2,~~
\tr P=r,~~
[P,A_{e_i}]=0~~(1\leq i\leq d).
\end{align*}
If this polynomial system has a real solution, the transfer principle for real closed fields~\cite[Theorem~2.80]{BPR2006} gives a real algebraic solution. Orthogonalizing a basis of the image of $P$ then gives an algebraic orthonormal basis. Its coordinates are constants of the reduction.

\begin{definition}
A symmetric ternary tensor $F$ is \emph{concise} if $A_x=0$ implies $x=0$. Its slice family is \emph{irreducible over $\R$} if it has no proper nonzero common invariant real subspace.
\end{definition}

The unused space
\begin{align*}
N=\{x:A_x=0\}
  =\bigcap_{y\in V}\ker A_y
\end{align*}
is invariant under every slice and contributes a zero summand. Repeated orthogonal splitting decomposes $F$ into zero directions and nonzero concise summands whose slices act irreducibly over $\R$. By Lemma~\ref{lem:orthogonal-split}, hardness for any one of these summands suffices.

Let $\A$ be the unital real associative algebra generated by the slices. A \emph{slice word} is a product of slices. Write $\E$ and $\OO$ for the real spans of words of even and odd length, respectively, including the empty product $I$ in $\E$. In particular,
\begin{align*}
\A=\E+\OO,~~
\E\E\subseteq\E,~~
\E\OO+\OO\E\subseteq\OO,~~
\OO\OO\subseteq\E.
\end{align*}
We call $\E$ the even slice algebra and write $\E_{\C}=\E\otimes_{\R}\C$ for its complexification.

\subsection{Evaluation of the tractable blocks}
\label{sec:tractability}

On a connected component, the block at one ternary vertex determines the block at every other ternary vertex. Within a harmonic plane, the two rank-one terms must alternate across edges.

\begin{proposition}
\label{prop:tractability}
If $F$ is real algebraic and $F\in\mathcal C_d$, then $\Hol_K(F)\in\FP$ for every fixed real number field $K$ containing the entries of $F$.
\end{proposition}

\begin{proof}
The orthogonal basis and coefficients in~\eqref{eq:tractable-class} satisfy polynomial equations over the real algebraic numbers. By transfer we can choose an algebraic decomposition. Work in a fixed finite extension of $K$ containing the basis coordinates, the coefficients and the imaginary unit $i$.

Expand the edge contractions in this basis. In a connected component containing a ternary vertex, every nonzero term uses the same block at all ternary vertices. Indeed, mixed entries vanish and unary leaves cannot connect two ternary vertices. We sum over the at most $d$ nonzero blocks.

A line block $\alpha t^3$ contributes $\alpha^{n_3}$ times the product of the corresponding unary coordinates, where $n_3$ is the number of ternary vertices.

For a harmonic plane with cubic $b(s^3-3st^2)$, put $\beta=(1,i)^{\mathsf T}$. The tensor on this plane is
\begin{align*}
\frac b2\bigl(\beta^{\otimes3}+\overline\beta^{\otimes3}\bigr),
\end{align*}
and the bilinear edge contractions satisfy
\begin{align*}
\beta^{\mathsf T}\beta
 =\overline\beta^{\mathsf T}\overline\beta=0,
~~
\beta^{\mathsf T}\overline\beta=2.
\end{align*}
Thus adjacent ternary vertices must select opposite summands. Delete the unary leaves and test the remaining graph for bipartiteness. If the remaining graph is nonbipartite, in particular if it has a loop, the contribution of this plane block is zero. Otherwise there are exactly two assignments of $\beta$ and $\overline\beta$, even if a single ternary vertex remains. For each assignment multiply the vertex factors $b/2$, the edge factors $2$ between ternary vertices and the contractions of the attached unaries with the chosen vectors. Sum the two products.

A connected component without a ternary vertex is a single edge joining two unary vertices. Its value is their bilinear contraction. Multiply the component values and convert the result to $K$. Each product has only linearly many factors. Clearing their denominators in the fixed extension gives polynomial bit lengths for the products and sums.
\end{proof}

\section{Four-cycle regularization and binary closure}
\label{sec:regularization}

\subsection{Positive regularization}

Throughout this section $F$ is a concise real symmetric ternary tensor. For the Perazzo cubic in the introduction, every slice is singular, so no nonempty chain of slices gives an invertible matrix. We replace pairs of slices by four-cycles. Their matrices span the same space as the products $A_uA_v$ and include a positive definite matrix.

Write $A_i=A_{e_i}$ for $i\in[d]$. For a field $\mathbb F$, let $M_d(\mathbb F)$ denote the space of $d\times d$ matrices over $\mathbb F$. Define $\Phi$ on $M_d(\R)$ by
\begin{align*}
\Phi(M)=\sum_{i=1}^d A_iMA_i.
\end{align*}
The operator $\Phi$ is self-adjoint for the Frobenius inner product. Total symmetry of $F$ gives
\begin{align}
\Phi(uv^{\mathsf T})=A_uA_v.
\label{eq:phi-rank-one}
\end{align}
Indeed, $A_i u=A_u e_i$ and $A_i v=A_v e_i$, so the sum of the corresponding rank-one matrices is $A_uA_v$.

\begin{figure}[htbp]
\centering
\begin{tikzpicture}[holant diagram,scale=1.05]
  \node[tensor] (a) at (0,1.35) {$F$};
  \node[tensor] (b) at (0,0) {$F$};
  \node[tensor] (u) at (2,1.35) {$F$};
  \node[tensor] (v) at (2,0) {$F$};
  \node[factor box] (pu) at (3.35,1.35) {$u$};
  \node[factor box] (pv) at (3.35,0) {$v$};
  \draw[thick] (a)--(u)--(v)--(b)--(a);
  \draw[thick] (u)--(pu);
  \draw[thick] (v)--(pv);
  \draw[thick] (a)--(-1.2,1.35) node[left]{$a$};
  \draw[thick] (b)--(-1.2,0) node[left]{$b$};
\end{tikzpicture}
\caption{The four-cycle gadget $K(u,v)$. For fixed exposed colors $a,b$, contraction around the cycle gives $\tr(A_aA_uA_vA_b)$. Both exposed ports lie on the outer face, so the gadget and chains of such gadgets can replace edges in planar instances.}
\label{fig:fourcycle}
\end{figure}
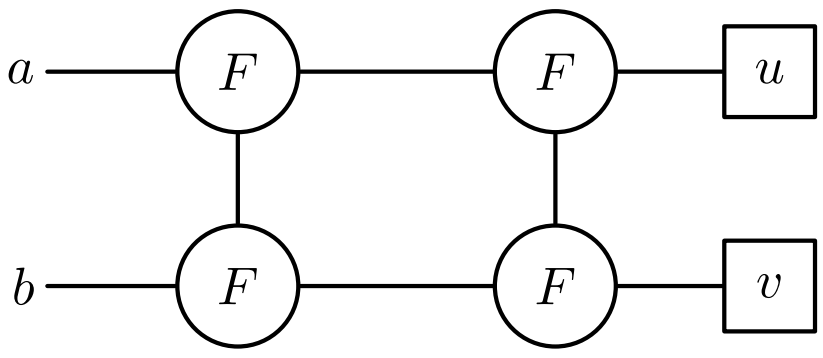

Applying $\Phi$ once more, we obtain the family of matrices
\begin{align}
K(u,v)=\Phi^2(uv^{\mathsf T}),
~~
K(u,v)_{ab}=\tr(A_aA_uA_vA_b).
\label{eq:fourcycle}
\end{align}
The trace formula follows from~\eqref{eq:phi-rank-one} and $A_i e_a=A_a e_i$. To realize $K(u,v)$, pin two adjacent vertices of a four-cycle by $u$ and $v$ and leave one port at each of the other two vertices, as in Figure~\ref{fig:fourcycle}. Interchanging the pins transposes the matrix, so $K(u,v)^{\mathsf T}=K(v,u)$.

\Needspace{9\baselineskip}
\begin{lemma}
\label{lem:positive}
Choose $u\in V$ so that $A_u$ has maximum rank among the slices. Then $H=K(u,u)$ is positive definite.
\end{lemma}

\begin{proof}
For every $z\in V$, equation~\eqref{eq:fourcycle} gives
\begin{align*}
z^{\mathsf T}Hz
 =\tr(A_zA_u^2A_z)
 =\|A_uA_z\|_{\mathrm F}^{\,2}.
\end{align*}
If $z^{\mathsf T}Hz=0$, then $A_uA_z=0$ and, by transposition, $A_zA_u=0$. With respect to the orthogonal decomposition $V=\im A_u\oplus\ker A_u$, the matrix $A_z$ is supported entirely on $\ker A_u$. If $A_z\neq0$, then, for every nonzero real $t$,
\begin{align*}
\rank(A_{u+tz})
 =\rank(A_u+tA_z)
 =\rank A_u+\rank A_z
 >\rank A_u,
\end{align*}
contrary to the choice of $u$. Thus $A_z=0$, and conciseness implies $z=0$.
\end{proof}

Let $r=\max_{x\in V}\rank A_x$. Some $r\times r$ minor of $A_x$ is a nonzero polynomial in $x$, so we can choose $u\in\Q^d$ with $\rank A_u=r$. We now let both pins vary and determine the span of the resulting matrices.

\begin{lemma}
\label{lem:fourcycle-span}
The four-cycle matrices satisfy
\begin{align*}
\Span_{\R}\{K(u,v):u,v\in V\}
 =\Span_{\R}\{A_uA_v:u,v\in V\}.
\end{align*}
Consequently, the unital associative algebra generated by the four-cycle matrices is $\E$.
\end{lemma}

\begin{proof}
Since $\Phi$ is self-adjoint, $\ker\Phi^2=\ker\Phi$ and hence $\im\Phi^2=\im\Phi$. The matrices $uv^{\mathsf T}$ span $M_d(\R)$, so~\eqref{eq:fourcycle} and~\eqref{eq:phi-rank-one} identify these images with the two spans in the statement. Every even word is a product of pairs of slices, with the empty product giving the identity.
\end{proof}

To study products of four-cycle matrices, we fix one pin and normalize by $H$ so that the resulting family contains the identity. The reflection symmetry of the four-cycle then gives a commutative multiplication with a unit.

\begin{lemma}
\label{lem:unital-product}
Fix $u$ as in Lemma~\ref{lem:positive}, put $H=K(u,u)$, and define
\begin{align*}
L_x=K(H^{-1}x,u)H^{-1},
~~ e=Hu.
\end{align*}
Then
\begin{align*}
L_xy=L_yx,~~ L_e=I,~~ L_xe=x.
\end{align*}
Thus $x*y=L_xy$ is a commutative bilinear product with unit $e$ on both $V$ and its complexification.
\end{lemma}

\begin{proof}
Reflection gives the identity
\begin{align*}
K(v,u)w=K(w,u)v.
\end{align*}
The $a$th coordinates of the two sides are $\tr(A_aA_vA_uA_w)$ and $\tr(A_aA_wA_uA_v)$. Transposition and cyclic invariance of the trace make them equal. Substituting $v=H^{-1}x$ and $w=H^{-1}y$ gives $L_xy=L_yx$. By definition $L_e=K(u,u)H^{-1}=I$, so $L_xe=L_ex=x$.
\end{proof}

\subsection{A prolongation criterion}
\label{sec:binary-closure}

At a single edge, the partition function is linear in the entries of the matrix placed there. Its values on the four-cycle matrices therefore determine its value on their entire span, identified in Lemma~\ref{lem:fourcycle-span}. If the same matrix occurs on $m$ edges, replacing all occurrences at once gives a homogeneous polynomial of degree $m$. We therefore need to know which polynomial identities hold on products of four-cycle matrices.

We first allow inverses and determine the Zariski closure of the group generated by the invertible four-cycle matrices. Section~\ref{sec:interpolation} explains why products alone suffice for interpolation. We use the multiplication of Lemma~\ref{lem:unital-product} to study the tangent space of the closure at the identity.

\paragraph{Lie algebras and prolongations.}
For a vector space $W$ over $\mathbb F$, write $\End_{\mathbb F}(W)$ for the algebra of linear maps from $W$ to itself and $\GL(W)$ for its group of invertible elements. In coordinates we write $\GL_n(\mathbb F)=\GL(\mathbb F^n)$. In this subsection $W$ is a nonzero finite-dimensional complex vector space. The Lie algebra $\Lie(G)$ of an algebraic subgroup $G\subseteq\GL(W)$ is its tangent space at the identity~\cite{Borel1991}. As a subspace of $\End_\C(W)$, $\Lie(G)$ is closed under the commutator bracket. In particular, $\mathfrak{gl}(W)=\Lie(\GL(W))=\End_\C(W)$. The Lie algebra $\mathfrak{sl}(W)$ of the determinant-one subgroup $\mathrm{SL}(W)$ consists of the traceless endomorphisms.

For a nondegenerate alternating form $\omega$ on $W$, the symplectic Lie algebra $\mathfrak{sp}(W,\omega)$ consists of the $X$ satisfying
\begin{align*}
\omega(Xu,v)+\omega(u,Xv)&=0~~(u,v\in W).
\end{align*}
Allowing $\lambda_X\omega(u,v)$ on the right for some $\lambda_X\in\C$ gives the conformal symplectic Lie algebra $\mathfrak{csp}(W,\omega)=\mathfrak{sp}(W,\omega)\oplus\C I$.

The \emph{second prolongation} of a Lie subalgebra $\mathfrak g\subseteq\mathfrak{gl}(W)$ consists of the symmetric trilinear maps whose partial evaluations lie in $\mathfrak g$. Explicitly,
\begin{align*}
\mathfrak g^{(2)}
&=\bigl\{T\in\operatorname{Hom}(\Sym^3 W,W):
T(x,y,\cdot)\in\mathfrak g\text{ for all }x,y\in W\bigr\}.
\end{align*}

\begin{theorem}[{Cartan, Kobayashi and Nagano~\cite{KobayashiNagano1964}, see Fu and Hwang~\cite[Theorem~1.1(1)]{FuHwang2012}}]
\label{thm:second-prolongation}
Let $\mathfrak g\subseteq\mathfrak{gl}(W)$ be a Lie subalgebra acting irreducibly on $W$. If $\mathfrak g^{(2)}\ne0$, then $\mathfrak g$ is one of
\begin{align*}
\mathfrak{gl}(W),~~
\mathfrak{sl}(W),~~
\mathfrak{sp}(W,\omega),~~
\mathfrak{csp}(W,\omega)
\end{align*}
in its standard representation. In the last two cases $\omega$ is nondegenerate and alternating.
\end{theorem}

\paragraph{The role of the unit.}
For an irreducible Lie algebra, Theorem~\ref{thm:second-prolongation} applies once we find a nonzero symmetric trilinear map whose partial evaluations lie in the algebra. We construct such a map from the multiplication and use the unit and commutativity to rule out the proper subalgebras on the list.

\begin{lemma}[Recognizing $\mathfrak{gl}(W)$ via left multiplications]
\label{lem:unital-prolongation}
Let $W$ carry a commutative bilinear multiplication $x*y$ with unit $e$, and write $L_xy=x*y$. If a Lie subalgebra $\mathfrak g\subseteq\End_\C(W)$ acts irreducibly and contains $L_x$ and $L_x^2$ for every $x\in W$, then $\mathfrak g=\mathfrak{gl}(W)$.
\end{lemma}

\begin{proof}
Polarization gives
\begin{align*}
L_xL_y+L_yL_x
&=L_{x+y}^2-L_x^2-L_y^2\in\mathfrak g.
\end{align*}
Define
\begin{align*}
T(x,y,z)&=x*(y*z)+y*(x*z)+z*(x*y).
\end{align*}
Commutativity makes $T$ fully symmetric, and fixing its first two arguments gives
\begin{align*}
T(x,y,\cdot)&=L_xL_y+L_yL_x+L_{x*y}\in\mathfrak g.
\end{align*}
Moreover, $T(e,e,z)=3z$, so $T\ne0$ and $\mathfrak g^{(2)}\ne0$.

The identity $L_e=I$ has nonzero trace, so it lies outside $\mathfrak{sl}(W)$. It also lies outside $\mathfrak{sp}(W,\omega)$ since $\omega(Iu,v)+\omega(u,Iv)=2\omega(u,v)$. Thus only the conformal symplectic case of Theorem~\ref{thm:second-prolongation} remains to be checked.

Suppose $\mathfrak g\subseteq\mathfrak{csp}(W,\omega)$. For $L_x$, the scalar multiplying $\omega$ is $\lambda(x)=2\tr(L_x)/\dim W$, a linear functional of $x$. Thus
\begin{align*}
\omega(x*y,z)+\omega(y,x*z)&=\lambda(x)\omega(y,z).
\end{align*}
Setting $z=e$ and subtracting the identity with $x$ and $y$ interchanged gives
\begin{align*}
2\omega(x,y)
&=\lambda(y)\omega(x,e)-\lambda(x)\omega(y,e).
\end{align*}
The right-hand side has rank at most two. Since $\omega$ is nondegenerate, $\dim W\le2$. In dimension two, $\mathfrak{csp}(W,\omega)=\mathfrak{gl}(W)$. In dimension one, $I\in\mathfrak g$ already gives the conclusion.
\end{proof}

A single affine line supplies both operators required by Lemma~\ref{lem:unital-prolongation}. Suppose an algebraic subgroup $G$ of $\GL(W)$ contains $I+tL_x$ whenever this matrix is invertible. Differentiating at $t=0$ gives $L_x\in\Lie(G)$. At any such $t$, translating the tangent vector back to the identity by right multiplication gives
\begin{align*}
L_x(I+tL_x)^{-1}&\in\Lie(G).
\end{align*}
Since $\Lie(G)$ is a vector space, differentiating again at $t=0$ gives $-L_x^2\in\Lie(G)$, as required in Lemma~\ref{lem:unital-prolongation}.

\subsection{The group generated by the four-cycle matrices}

Let $G$ be the complex Zariski closure in $\GL_d(\C)$ of the group generated by all invertible $K(u,v)$ with $u,v\in\R^d$. Write $\E_\C^\times$ for the group of units of $\E_\C$. We show that $G$ contains every unit by determining its Lie algebra one block at a time and proving that the blocks vary independently.

\begin{theorem}[Zariski closure of the four-cycle group]
\label{thm:binary-closure}
For every concise real symmetric ternary tensor $F$,
\begin{align*}
G&=\E_\C^{\times}.
\end{align*}
\end{theorem}

\begin{proof}
\emph{Step 1. The generated algebra and complex parameters.} Every $K(u,v)$ with real pins belongs to $\E$ by Lemma~\ref{lem:fourcycle-span}. The characteristic polynomial of an invertible matrix expresses its inverse as a polynomial in that matrix. Hence $\E_\C^\times=\E_\C\cap\GL_d(\C)$ is closed in $\GL_d(\C)$ and contains $G$.

By Lemma~\ref{lem:positive}, $\det K(u,v)$ is nonzero at some real pair $(u,u)$ and hence throughout a nonempty open set of real parameters. If a linear functional vanishes on every invertible real $K(u,v)$, its composition with $K$ vanishes on that open set and hence is identically zero. Thus the invertible members span the same space as the whole family. By Lemma~\ref{lem:fourcycle-span}, the complex algebra $\Alg_\C(G)$ generated by $G$ satisfies
\begin{align*}
\Alg_\C(G)&=\E_\C.
\end{align*}
Next let $p$ be a regular function on $\GL_d(\C)$ vanishing on $G$. Substitute $K(u,v)$ into $p$ and clear powers of the determinant. The resulting polynomial vanishes on the same real open set and hence identically. Thus $G$ also contains every invertible $K(u,v)$ with complex parameters.

\emph{Step 2. Connectedness.} The parameter set
\begin{align*}
U&=\{(u,v)\in\C^{2d}:\det K(u,v)\ne0\}
\end{align*}
is nonempty and irreducible. Its image under $K$ lies in a single connected component of $G$, because an algebraic group has finitely many components, each open and closed~\cite{Borel1991}. We show that this component is $G^\circ$, the identity component.

Choose $u\in\R^d$ of maximum slice rank and put $H=K(u,u)$, which is positive definite by Lemma~\ref{lem:positive}. Write $H=Q\diag(\lambda_1,\ldots,\lambda_d)Q^{\mathsf T}$, with $Q$ orthogonal and all $\lambda_j>0$, and define $H^t$ for real $t$ by this diagonalization. For any regular function $p$ on $\GL_d(\C)$, its value at $H^t$ is a finite sum
\begin{align*}
p(H^t)&=\sum_{j=1}^r c_j\mu_j^t,
\end{align*}
where, after combining equal bases, the $\mu_j$ are distinct positive real numbers. Powers of the determinant in the denominator merely allow negative exponents in the products defining these bases. If $p$ vanishes on $G$, then $p(H^n)=0$ for every nonnegative integer $n$. The Vandermonde system for $n=0,\ldots,r-1$ gives $c_j=0$ for every $j$. Hence $p(H^t)=0$ for every real $t$, and therefore $H^t\in G$.

The continuous path $t\mapsto H^t$, for $0\le t\le1$, connects $I$ to $H$ inside $G$. Algebraic components are also open and closed in the complex analytic topology, so $H\in G^\circ$. Hence $K(U)\subseteq G^\circ$. Since $K(U)$ contains all the generators and $G^\circ$ is closed, $G=G^\circ$.

\emph{Step 3. Left multiplications and their squares.} Use the product of Lemma~\ref{lem:unital-product} for this choice of $u,H$. Each $L_x$ lies in $\E_\C$, and bilinearity of $K$ gives
\begin{align*}
I+tL_x&=K(u+tH^{-1}x,u)H^{-1}.
\end{align*}
Whenever the matrix on the left is invertible, both factors on the right belong to $G$ by Step~1. Thus the differentiation argument following Lemma~\ref{lem:unital-prolongation} gives, for $\mathfrak g=\Lie(G)$,
\begin{align*}
L_x,\ L_x^2&\in\mathfrak g~~(x\in\C^d).
\end{align*}
We next restrict the multiplication to the simple $\E_\C$-modules in $\C^d$. To apply Lemma~\ref{lem:unital-prolongation}, we need a unit on each summand. We obtain these units from the \emph{commutant} of $\E_\C$, the algebra of matrices commuting with every element of $\E_\C$.

\emph{Step 4. Restricting the multiplication to the simple summands.} We first show that each simple module occurs with multiplicity one.

The algebra $\E_\C$ is closed under Hermitian adjoint because the slices are real symmetric and reversing an even word preserves its parity. The adjoint preserves the Jacobson radical, since it maps nilpotent two-sided ideals to nilpotent two-sided ideals. For each $X$ in the radical, $X^*X$ is both positive semidefinite and nilpotent, whence $X=0$. Thus $\E_\C$ is semisimple. The standard decomposition of $\E_\C$ and its action on $\C^d$ has the form
\begin{align*}
\C^d&\simeq\bigoplus_i\bigl(W_i\otimes\C^{m_i}\bigr),\\
\E_\C&\simeq\bigoplus_i\bigl(\End_\C(W_i)\otimes I_{m_i}\bigr),
\end{align*}
where the $W_i$ are pairwise nonisomorphic simple modules and $m_i$ are their multiplicities~\cite{Jacobson1989}. The commutant is $\bigoplus_i(I_{W_i}\otimes\End_\C(\C^{m_i}))$.

Let $C$ belong to the commutant. Since $C$ commutes with every $L_y$, we have
\begin{align*}
L_{Ce}y&=L_yCe=C L_ye=Cy.
\end{align*}
Hence $C=L_{Ce}\in\E_\C$. The commutant is contained in the algebra and therefore equals its center. The displayed form of the commutant now forces $m_i=1$ for all $i$. Thus
\begin{align*}
\C^d&=\bigoplus_i W_i,\\
\E_\C&=\bigoplus_i\End_\C(W_i).
\end{align*}
Let $P_i$ be the central projection onto $W_i$. For all $x,y$,
\begin{align*}
L_{P_i x}y&=L_yP_i x=P_iL_yx=P_iL_xy,\\
L_{P_i e}&=P_i.
\end{align*}
Thus the multiplication restricts to $W_i$ with unit $\varepsilon_i=P_i e$. For $x\in W_i$, the operator $L_x$ vanishes on all other blocks and satisfies $L_x\varepsilon_i=x$.

\emph{Step 5. The projection onto each block is full.} Let $\mathfrak g_i$ be the projection of $\mathfrak g$ to $\End_\C(W_i)$. If a subspace of $W_i$ is invariant under $\mathfrak g_i$, its stabilizer in $G$ is a closed subgroup with Lie algebra $\mathfrak g$. The stabilizer has the same dimension as $G$ and hence equals $G$ by connectedness. The subspace is then invariant under $\Alg_\C(G)=\E_\C$, whose restriction to $W_i$ is $\End_\C(W_i)$. Hence $\mathfrak g_i$ acts irreducibly.

The restricted multiplication has a unit, and its left multiplications and their squares belong to $\mathfrak g_i$ by Step~3. Lemma~\ref{lem:unital-prolongation} gives
\begin{align*}
\mathfrak g_i&=\mathfrak{gl}(W_i).
\end{align*}

\emph{Step 6. The blocks are independent.} Surjectivity of the individual projections still allows relations between blocks. We show that $\mathfrak g$ contains every operator supported on a single block. For $X\in\End_\C(W_i)$, let $\iota_i(X)$ act as $X$ on $W_i$ and as zero on the other summands. Set
\begin{align*}
\mathfrak h_i&=\{X\in\End_\C(W_i):\iota_i(X)\in\mathfrak g\}.
\end{align*}
The subspace $\mathfrak h_i$ is an ideal of $\mathfrak g_i$. Indeed, given $X\in\mathfrak h_i$ and $Y\in\mathfrak g_i$, choose a lift $\widetilde Y\in\mathfrak g$. Then $[\iota_i(X),\widetilde Y]=\iota_i([X,Y])\in\mathfrak g$. By Step~4 the ideal contains all the left multiplications on $W_i$, including the identity since $P_i=L_{\varepsilon_i}$.

The map $x\mapsto L_x|_{W_i}$ on $W_i$ is injective, since evaluation at $\varepsilon_i$ recovers $x$. If $\dim W_i>1$, the image cannot lie in the one-dimensional center of $\mathfrak{gl}(W_i)$. Commuting a noncentral left multiplication with a suitable endomorphism gives a nonzero element of the ideal $\mathfrak h_i\cap\mathfrak{sl}(W_i)$ of $\mathfrak{sl}(W_i)$. By simplicity of $\mathfrak{sl}(W_i)$, $\mathfrak h_i$ contains $\mathfrak{sl}(W_i)$. Together with the identity this gives $\mathfrak h_i=\mathfrak{gl}(W_i)$. In dimension one the identity suffices.

Thus $\mathfrak g$ contains every block independently, and $\mathfrak g=\E_\C$. Finally, $\E_\C^\times$ is a product of complex general linear groups, hence is connected. Its closed subgroup $G$ has the same Lie algebra and dimension, so $G=\E_\C^\times$.
\end{proof}

\section{Interpolation and single-signature hardness}
\label{sec:interpolation}

The generators in Theorem~\ref{thm:binary-closure} use arbitrary real pins. To obtain a finite unary witness, we first select finitely many rational pins that preserve the Zariski closure. A chain of gadgets can multiply the resulting generators but has no operation for taking inverses. We show how such chains suffice to interpolate any fixed finite set of algebraic matrices in $\E_\C$.

For the interpolation results, fix a concise real algebraic symmetric ternary tensor $F$ on $\R^d$. We work in a number field containing all the algebraic constants of the reduction.

\subsection{Finite generators over a number field}

Nosan et al.\ bound the length of strictly increasing chains of Zariski closures of subgroups of $\GL_n(\mathbb K)$ for fixed $n$ and a fixed number field $\mathbb K$. Thus we can preserve the closure by choosing finitely many generators. We give a direct proof for the connected case needed here.

\begin{lemma}[{Nosan et al.~\cite{NosanEtAl2022}, a consequence of \href{https://arxiv.org/pdf/2106.01853\#page=14}{Corollary~12} in the full version}]
\label{lem:finite-generators}
Let $\mathbb K$ be a number field and let $\Gamma\leq\GL_n(\mathbb K)$ be a subgroup. If its complex Zariski closure $G$ is connected, then some finite subset of $\Gamma$ generates a Zariski-dense subgroup of $G$.
\end{lemma}

\begin{proof}
Among the finitely generated subgroups of $\Gamma$, choose one whose Zariski closure $H$ has maximal dimension. For every $\gamma\in\Gamma$, let $H_\gamma$ be the closure obtained by adjoining $\gamma$ to the chosen subgroup. Then $H\subseteq H_\gamma$ and $\dim H_\gamma=\dim H$. Hence $H_\gamma^\circ=H^\circ$, and $\gamma$ normalizes $H^\circ$. The normalizer is Zariski closed, so $H^\circ$ is normal in $G$.

To show that $G/H^\circ$ is trivial, we use a representation over $\mathbb K$. Both $G$ and $H$ are defined over $\mathbb K$. Indeed, in each bounded degree the polynomials vanishing on a set of $\mathbb K$-points form the kernel of a system of linear equations over $\mathbb K$. Here we include the inverse determinant as an additional coordinate. The identity component $H^\circ$ is also defined over $\mathbb K$, since it is preserved by every automorphism of $\C$ fixing $\mathbb K$ and the characteristic is zero. Thus there is a finite-dimensional representation
\begin{align*}
\rho:G\longrightarrow\GL_N
\end{align*}
defined over $\mathbb K$ with kernel $H^\circ$~\cite[Corollary~5.19]{Milne2022}.

For every $\gamma\in\Gamma$, the group $\rho(H_\gamma)$ is finite because $H_\gamma^\circ=H^\circ$. Thus every element of $\rho(\Gamma)\subseteq\GL_N(\mathbb K)$ has finite order. Each eigenvalue $\zeta$ of a matrix in $\rho(\Gamma)$ is a root of unity satisfying
\begin{align*}
[\mathbb Q(\zeta):\mathbb Q]\leq N[\mathbb K:\mathbb Q].
\end{align*}
Only finitely many roots of unity have this bounded degree. Finite-order matrices in characteristic zero are diagonalizable, so there is one positive integer $M$ such that $\rho(\gamma)^M=I$ for every $\gamma\in\Gamma$. Zariski density extends this identity to every $g\in G$. Differentiating at the identity gives $M\,d\rho=0$. Consequently $\Lie(G)=\Lie(H^\circ)$. Since $G$ is connected and contains the closed subgroup $H^\circ$ of the same dimension, $H^\circ=G$. The chosen subgroup is therefore dense in $G$.
\end{proof}

We can now choose the rational pins once for $F$, independently of the input graph.

\begin{corollary}[Finitely many four-cycle generators]
\label{cor:finite-fourcycles}
There is a finite collection $\mathcal S$ of invertible matrices $K(u,v)$ with $u,v\in\Q^d$ that generates a Zariski-dense subgroup of $\E_\C^\times$.
\end{corollary}

\begin{proof}
Let $\mathbb K$ be the number field generated by the entries of $F$. For rational $u,v$, the entries of $K(u,v)$ belong to $\mathbb K$. By Lemma~\ref{lem:positive}, the set of parameters with $\det K(u,v)\ne0$ is a nonempty open set in $\R^{2d}$ with a dense set of rational points. The polynomial argument in Step~1 of Theorem~\ref{thm:binary-closure} now shows that the invertible matrices with rational pins generate a group with the same Zariski closure as those with real pins. This closure is the connected group $\E_\C^\times$.

Apply Lemma~\ref{lem:finite-generators} to the subgroup generated by the invertible matrices with rational pins. Express each of the resulting generators as a word in four-cycle matrices and their inverses. Take $\mathcal S$ to consist of the four-cycle matrices occurring in these words.
\end{proof}

\subsection{Positive words and unary simulation}

In Holant interpolation one replaces all occurrences of a signature by the same gadget and regards the partition function as a homogeneous polynomial in its entries~\cite[Section~5.1]{CLXsym}. Our reduction stores the generators $\mathcal S$ of Corollary~\ref{cor:finite-fourcycles} and their pins. A chain of four-cycles realizes a \emph{positive word}, a product of matrices from $\mathcal S$ without inverses. We include the empty word.

Write $\langle\mathcal S\rangle$ for the group generated by $\mathcal S$. Although the density statement concerns this group, positive words alone span the monomial vectors needed for interpolation. The span also contains the vectors corresponding to singular targets in $\E_\C$.

\Needspace{10\baselineskip}
\begin{theorem}[Effective simulation of the even algebra]
\label{thm:interpolation}
Let $\mathcal B\subseteq\E_\C$ be a fixed finite set of complex algebraic binary matrices. There is a fixed finite set $\mathcal R_F\subseteq\mathbb Q^d$ such that, for every fixed finite set $\mathcal U$ of complex algebraic unary signatures,
\begin{align*}
\operatorname{Holant}(\{F\}\cup\mathcal B\cup\mathcal U)
\le_T^p
\operatorname{Holant}(\{F\}\cup\mathcal U\cup\mathcal R_F).
\end{align*}
The reduction uses only positive words and preserves planarity. It also works for unary vectors supplied as input over a fixed number field, leaving these vectors unchanged and introducing only unaries from $\mathcal R_F$.
\end{theorem}

\begin{proof}
\emph{Polynomial interpolation.} Let $\mathcal R_F$ consist of the rational pins used to realize the matrices in $\mathcal S$. First consider a single target matrix $B$ occurring $m\geq1$ times in the instance. Replacing every occurrence by the same ordered matrix $X$ gives a partition function $Z(X)$ homogeneous of degree $m$ in the $d^2$ entries of $X$. Let $\nu_m(X)$ list all monomials of that degree. The length of $\nu_m(X)$ is
\begin{align*}
D_m=\binom{m+d^2-1}{d^2-1}.
\end{align*}
Thus $Z(X)=\ell(\nu_m(X))$ for a linear functional $\ell$ determined by the instance. To recover $Z(B)$, it suffices to express $\nu_m(B)$ as a linear combination of the vectors $\nu_m(W)$ for positive words $W$. We take all spans over $\C$.

\emph{A basis of positive words.} Left multiplication by a matrix $A$ induces a linear operator $T_A$ satisfying
\begin{align*}
T_A\nu_m(X)=\nu_m(AX),~~ T_{AB}=T_AT_B.
\end{align*}
Identify each word with its matrix product. Start a queue with the empty word $I$ and retain $\nu_m(I)$. On removing a word $W$ from the queue, test the extensions $AW$ for $A\in\mathcal S$. Retain $\nu_m(AW)$ and enqueue $AW$ precisely when the vector is independent of those already retained. At most $D_m$ words enter the queue. Each nonempty word has a shorter predecessor, so the maximum length is at most $D_m-1$. We test at most $|\mathcal S|D_m$ extensions.

Let $\mathcal W$ be the span of the retained vectors at termination. For each $A\in\mathcal S$, we have tested $T_A$ on every retained vector, so $T_A\mathcal W\subseteq\mathcal W$. Each such operator is invertible on the ambient monomial space. Its restriction to the finite-dimensional invariant space $\mathcal W$ is injective and hence surjective. Thus $\mathcal W$ is also invariant under $T_A^{-1}$. Since it contains $\nu_m(I)$, it contains $\nu_m(g)$ for every $g\in\langle\mathcal S\rangle$.

Let $f$ be any linear functional vanishing on $\mathcal W$. The polynomial $f(\nu_m(X))$ vanishes on $\langle\mathcal S\rangle$, hence on $\E_\C^\times$ by Corollary~\ref{cor:finite-fourcycles}. Since the determinant is nonzero at $I$, the unit group is dense in $\E_\C$. Thus $f(\nu_m(B))=0$ even if $B$ is singular. As this holds for every such $f$, we have $\nu_m(B)\in\mathcal W$.

\emph{The reduction.} Let $W_1,\ldots,W_q$ be the retained words, where $q\leq D_m$. Solve the consistent linear system
\begin{align*}
\nu_m(B)=\sum_{j=1}^q c_j\nu_m(W_j).
\end{align*}
All entries of the system lie in the fixed number field, so exact elimination gives coefficients $c_j$ in the same field. Applying $\ell$ yields
\begin{align*}
Z(B)=\sum_{j=1}^q c_jZ(W_j).
\end{align*}
To obtain $Z(W_j)$, replace all marked occurrences of $B$ by the same word $W_j$ and query the oracle. A word of length $t$ uses $4t$ copies of $F$ and $2t$ pins from $\mathcal R_F$.

The empty word is an identity wire. Removing its binary vertex joins the two incident half-edges. A closed wire with no remaining vertices contributes the known scalar $d$. The same convention covers cycles of binary vertices. All other replacements are chains with ordered external ports, so loops and parallel edges require no additional cases.

\emph{Bit complexity.} For fixed $d$, the dimension $D_m$ is polynomial in $m$. Generator entries have bounded bit length in a fixed rational basis of the number field. A word of length at most $D_m-1$ therefore has coordinate bit length $O(D_m)$, and its degree-$m$ monomials have polynomial bit length. The rank tests and the final linear system thus have polynomial size. Standard determinant bounds give a solution of polynomial bit length. Every oracle query has polynomial size and introduces only fixed pins.

The oracle answers also have polynomial bit length. Consider a query with $N$ vertices, and let $B_{\mathrm{in}}$ be the total bit length of the original unary coordinates. Clear the denominators of the input coordinates and of the structure constants of the fixed number field. A common denominator has $O(B_{\mathrm{in}}+N)$ bits. Each assignment contributes a numerator with $O(B_{\mathrm{in}}+N)$ bits, and there are at most $d^{O(N)}$ assignments. The answer therefore has polynomial coordinate length. The argument applies equally to a fixed unary set and to unary vectors encoded over a fixed number field.

For several binary signatures we apply the reduction successively. Their number is fixed, so the total time remains polynomial. Each chain can be placed along the edge it replaces, since both ports of a four-cycle gadget lie on the outer face. Removing identity wires also preserves planarity.
\end{proof}

The unit $e$ of Lemma~\ref{lem:unital-product} also lets us eliminate complex unaries. Indeed, $e$ is real and every unary $v$ satisfies $v=L_ve$ with $L_v\in\E_\C$.

\begin{corollary}[A fixed finite real unary set]
\label{lem:finite-palette}
For every fixed finite set $\mathcal B\subseteq\E_\C$ of complex algebraic binary matrices and every fixed finite set $\mathcal U$ of complex algebraic unary signatures, there is a fixed finite set $\mathcal U_0$ of real algebraic unary signatures such that
\begin{align*}
\operatorname{Holant}(\{F\}\cup\mathcal B\cup\mathcal U)
\le_T^p
\operatorname{Holant}(\{F\}\cup\mathcal U_0).
\end{align*}
The reduction preserves planarity.
\end{corollary}

\begin{proof}
Choose $u\in\Q^d$ of maximum slice rank as in the observation following Lemma~\ref{lem:positive}. Put $H=K(u,u)$ and $e=Hu$. The vector $e$ is fixed and real algebraic. For each $v\in\mathcal U$, Lemma~\ref{lem:unital-product} gives
\begin{align*}
L_v=K(H^{-1}v,u)H^{-1}\in\E_\C,~~ L_ve=v.
\end{align*}
Here $H^{-1}\in\E$ because $H$ is an invertible member of the unital matrix algebra $\E$. The entries of $L_v$ are algebraic. Replace each occurrence of $v$ by an ordered binary vertex carrying $L_v$ attached to a unary vertex carrying $e$. The replacement realizes $v$ even on an edge joining two unaries.

Apply Theorem~\ref{thm:interpolation} to the fixed finite binary set $\mathcal B\cup\{L_v:v\in\mathcal U\}$. The resulting oracle instances use only $F$ and the finite real algebraic unary set $\mathcal U_0=\mathcal R_F\cup\{e\}$. Both substitutions are local planar operations.
\end{proof}

\subsection{The even slice algebra on an irreducible summand}
\label{sec:native-algebra}

The even slice algebra $\E$ determines the scope of the simulation in Theorem~\ref{thm:interpolation}. By Lemma~\ref{lem:orthogonal-split}, we can study one irreducible summand at a time. Throughout this subsection $F$ is a nonzero real symmetric trilinear form whose slices act irreducibly on $V$. We first determine the full slice algebra $\A$ and then its even part.

\begin{lemma}
\label{lem:full-slice-algebra}
The slices generate the full matrix algebra $\A=\End_{\R}(V)$.
\end{lemma}

\begin{proof}
Since the generators are symmetric, both $\A$ and its commutant are closed under transpose. Each eigenspace of a symmetric operator in the commutant is invariant under every slice. Irreducibility forces the operator to be scalar. Thus every element of the commutant has scalar symmetric part. It remains to exclude a nonzero skew-symmetric element $K$.

Suppose such a $K$ exists. Since $K^2$ is symmetric and commutes with $\A$, we have $K^2=-cI$, where $c>0$ follows from $K\ne0$ and $\langle K^2x,x\rangle=-\|Kx\|^2$. Put $J=c^{-1/2}K$. Commutation with each slice and~\eqref{eq:slice-symmetry} give
\begin{align*}
A_{Jx}y=A_yJx=JA_yx=JA_xy.
\end{align*}
Thus $A_{Jx}=JA_x$. The matrix $A_{Jx}$ is symmetric and $JA_x$ is skew-symmetric, so both vanish. Since $J$ is invertible, every slice vanishes, contradicting $F\ne0$.

The commutant of $\A$ is therefore $\R I$, and that of its complexification is $\C I$. Since the complexified algebra is closed under Hermitian adjoint, the orthogonal projection onto any invariant subspace belongs to this commutant. The action is therefore irreducible, and Burnside's theorem gives the full complex matrix algebra~\cite{Jacobson1989}. Comparing dimensions gives $\A=\End_{\R}(V)$.
\end{proof}

The parity of slice words now determines the even algebra. If the even and odd spans meet nontrivially, simplicity forces them to coincide. Otherwise the parity defines an involution of the full matrix algebra.

\begin{lemma}
\label{lem:even-algebra-dichotomy}
Either $\E=\End_{\R}(V)$, or $\dim_{\R}V=2m$ and there is an orthogonal complex structure $J$ such that
\begin{align*}
J^2=-I,~~ JA_x=-A_xJ~~(x\in V),~~
\E=\{T\in\End_{\R}(V):TJ=JT\}\simeq M_m(\C)
\end{align*}
as real algebras. In the second case, for real algebraic $F$ we can choose both $J$ and an adapted orthonormal basis over the real algebraic numbers.
\end{lemma}

\begin{proof}
The parity rules make $\E\cap\OO$ a two-sided ideal of $\A$. By Lemma~\ref{lem:full-slice-algebra}, either $\E\cap\OO=\A$, in which case $\E=\A$, or $\E\cap\OO=0$.

In the latter case $\A=\E\oplus\OO$, and the map $\sigma(E+O)=E-O$ for $E\in\E$ and $O\in\OO$ is an algebra automorphism satisfying $\sigma^2=1$. Reversing a slice word preserves its parity, so $\sigma$ also commutes with transpose. Every automorphism of a full real matrix algebra is inner~\cite{Jacobson1989}. Write $\sigma(T)=STS^{-1}$ with $S$ real and invertible. Comparing $\sigma(T^{\mathsf T})$ with $\sigma(T)^{\mathsf T}$ shows that $S^{\mathsf T}S$ commutes with every matrix. Hence $S^{\mathsf T}S=cI$ for $c>0$, and rescaling $S$ makes it orthogonal. The identity $\sigma^2=1$ then implies $S^2=\lambda I$ with $\lambda\in\{1,-1\}$.

If $S^2=I$, the eigenspaces of $S$ for $+1$ and $-1$ are orthogonal, and every slice interchanges them since $\sigma(A_x)=-A_x$. Among any three eigenvectors of $S$, two have the same eigenvalue. By symmetry we can put these two vectors in the last two arguments of $F$. Orthogonality makes the trilinear form vanish on every such triple. The eigenvectors span $V$, contradicting $F\ne0$. Hence $S^2=-I$. Set $J=S$. The fixed algebra of $\sigma$ is $\E$, which is precisely the centralizer of $J$.

When $F$ has algebraic entries, choose bases of $\E$ and $\OO$ from words in the coordinate slices. The grading automorphism $\sigma$ then has algebraic coefficients. The equations $ST=\sigma(T)S$ on a matrix basis form a homogeneous linear system with algebraic coefficients. For any solution $S'$ the matrix $S^{-1}S'$ commutes with the full matrix algebra, so the solution space is one-dimensional. Gaussian elimination therefore supplies a nonzero algebraic solution, which is invertible. The normalization by $\sqrt c$ remains algebraic. Finally, successive orthogonal choices of unit vectors and their $J$-images give an algebraic orthonormal basis adapted to $J$.
\end{proof}

In the second case, orthogonality of $J$ and anticommutation of the slices imply
\begin{align*}
F(Jx,y,z)=F(x,Jy,z)=F(x,y,Jz).
\end{align*}
For example, $A_xJ=-JA_x$ and $J^{\mathsf T}=-J$ give equality of the last two expressions, and symmetry gives the first. After complexification, $F$ vanishes on any triple of eigenvectors involving both eigenspaces of $J$. We use the vanishing of these mixed terms in Section~\ref{sec:complex-hardness}.

\subsection{Boolean targets and real two-dimensional restrictions}
\label{sec:real-hardness}

Suppose $\dim V>1$ and $\E=\End_\R(V)$ for a concise real algebraic $F$. Theorem~\ref{thm:interpolation} allows us to simulate $RR^{\mathsf T}$ on an edge for any real algebraic linear map $R\colon\R^2\to V$. We seek a map $R$ for which the restriction $p_F(Rz)$ gives a hard Boolean signature.

We first extract a sufficient condition for hardness from the Boolean dichotomy of Cai, Lu and Xia. Write $q=[q_0,q_1,q_2,q_3]$ for a symmetric ternary Boolean signature, where $q_j$ is its value on inputs of Hamming weight $j$. Its cubic is $q_0x^3+3q_1x^2y+3q_2xy^2+q_3y^3$.

\begin{lemma}[{A test for planar Boolean hardness from~\cite[Theorem~4.1]{CLXsym} and~\cite{CLX,CaiLuXia2020}}]
\label{lem:boolean-hardness}
For a complex algebraic symmetric ternary Boolean signature $q$, put
\begin{align*}
\Delta(q)&=(q_0-q_2)q_2-q_1(q_1-q_3).
\end{align*}
If $\Delta(q)\ne0$ and $(q_0+q_2,q_1+q_3)\ne(0,0)$, there is a finite set $\mathcal U_q$ of complex algebraic unaries such that $\operatorname{Holant}(\{q\}\cup\mathcal U_q)$ is $\shP$-hard even on planar multigraphs.
\end{lemma}

\begin{proof}
A degenerate symmetric ternary signature has the form $[a^3,a^2b,ab^2,b^3]$, for which $\Delta$ vanishes. Thus $\Delta(q)\ne0$ excludes degeneracy. The first remaining tractable class requires constants $\alpha,\beta$, not both zero, satisfying
\begin{align*}
\alpha(q_0-q_2)+\beta q_1=0,~~
\alpha(q_1-q_3)+\beta q_2=0.
\end{align*}
The determinant of this system is $\Delta(q)$. The other applicable class requires $q_0+q_2=q_1+q_3=0$. The hypotheses exclude both classes. In the authors' version of~\cite{CLX}, \href{https://pages.cs.wisc.edu/~jyc/papers/asymmetric-boolean-holant-star.pdf\#page=2}{footnote~1} specifies algebraic weights, and \href{https://pages.cs.wisc.edu/~jyc/papers/asymmetric-boolean-holant-star.pdf\#page=4}{Theorem~2.1, Definition~2.2 and footnote~4} give planar hardness for a finite subset of $\{q\}\cup\mathcal U$, where $\mathcal U$ consists of all complex algebraic unaries.
\end{proof}

To apply the Boolean test, we need a plane on which the cubic does not reduce to a single cube. We also give the complex normal forms needed in Section~\ref{sec:complex-hardness}.

\begin{lemma}[Plane restrictions detect pure cubes]
\label{lem:binary-restriction}
Let $\mathbb F$ be $\R$ or $\C$, and let $p$ be a nonzero homogeneous cubic on $\mathbb F^n$ with algebraic coefficients. Call a scalar multiple of the cube of a linear form a \emph{pure cube}. If $p$ is not a pure cube, there is an algebraic rank-two map $R\colon\mathbb F^2\to\mathbb F^n$ such that $p(Rz)$ is not a pure cube. Over $\R$, a further algebraic change of coordinates puts the restriction, up to a nonzero scalar, into one of the forms
\begin{align*}
x^2y,~~ xy(x+y),~~ x(x^2+y^2).
\end{align*}
Over $\C$, the corresponding tensor can be put into one of the forms
\begin{align*}
P_{\mathrm d}&=a^{\otimes3}+b^{\otimes3},~~
a=(1,0)^{\mathsf T},~~b=(1,1)^{\mathsf T},\\
P_{\mathrm r}&=a\otimes a\otimes b+a\otimes b\otimes a+b\otimes a\otimes a,~~
a=(1,0)^{\mathsf T},~~b=(0,1)^{\mathsf T}.
\end{align*}
Over $\C$ we absorb any remaining nonzero scalar into $R$.
\end{lemma}

\begin{proof}
Let $T$ be the symmetric polarization, so that $p(x)=T(x,x,x)$, and choose an algebraic vector $a$ with $p(a)\ne0$. Suppose that $p(sa+tb)$ were a pure cube for every algebraic $b$. Comparing the coefficients of $s^3$, $s^2t$, and $t^3$ gives
\begin{align*}
T(a,a,b)^3=p(a)^2p(b).
\end{align*}
Algebraic points are Zariski dense in $\mathbb F^n$, so the identity holds for all $b$. The identity expresses $p$ as a scalar multiple of the cube of $T(a,a,\cdot)$, a contradiction. Thus some algebraic $b$ gives a restriction that is not a pure cube. In particular, $a,b$ are linearly independent.

A binary cubic that is not a pure cube has either a double root and a simple root or three distinct roots on the complex projective line. Over $\R$, the latter roots are either all real or consist of one real root and a conjugate pair. Real projective coordinate changes give the three displayed real forms. All coordinates can be taken algebraic because the roots are algebraic. Over $\C$, a projective coordinate change sends any three distinct roots to the three roots of $x^3+(x+y)^3$, and a double root and a simple root to the corresponding roots of $3x^2y$. These are the cubics of $P_{\mathrm d}$ and $P_{\mathrm r}$. The coordinate changes are algebraic, and an algebraic cube root absorbs the remaining scalar.
\end{proof}

\begin{proposition}[Hardness when the even slice algebra is full]
\label{prop:real-full-hardness}
Let $F$ be a concise real algebraic tensor whose slices act irreducibly on $V$. If $\dim V>1$ and $\E=\End_{\R}(V)$, then a fixed finite set of real algebraic unaries makes the Holant problem for $F$ $\shP$-hard on planar multigraphs.
\end{proposition}

\begin{proof}
Conciseness excludes a pure cube in dimension greater than one. Apply Lemma~\ref{lem:binary-restriction} to $p_F$. After rescaling by nonzero constants, the three real normal forms give the Boolean signatures
\begin{align*}
q^{(1)}=[0,1,0,0],~~
q^{(2)}=[0,1,1,0],~~
q^{(3)}=[3,0,1,0].
\end{align*}
The three signatures have $\Delta$ values $-1,-2,2$, respectively, and each satisfies $(q_0+q_2,q_1+q_3)\ne(0,0)$. Lemma~\ref{lem:boolean-hardness} gives hardness in all three cases.

Let $R\colon\R^2\to V$ be the algebraic rank-two restriction just chosen, and let $h=(R^{\mathsf T})^{\otimes3}F$ be its Boolean tensor. Put $B=RR^{\mathsf T}\in\E$. In an instance over $h$ and the complex algebraic unaries from Lemma~\ref{lem:boolean-hardness}, replace each ternary vertex by $F$, insert $B$ on each edge whose two ends are ternary ports, and replace a unary $v$ adjacent to a ternary vertex by $Rv$. Each internal edge contracts the two copies of $R$ to $RR^{\mathsf T}$, including when both ports lie on the same vertex. Evaluate an edge joining two unaries separately.

Apply Corollary~\ref{lem:finite-palette} to $B$ and the images of these unaries under $R$. The resulting planar oracle instances use only $F$ and finitely many real algebraic unaries.
\end{proof}

\subsection{Hardness for an orthogonal complex structure}
\label{sec:complex-hardness}

Suppose now that $F$ is real algebraic and the second case of Lemma~\ref{lem:even-algebra-dichotomy} holds. To apply Theorem~\ref{thm:interpolation}, we need an edge matrix commuting with $J$. We express $F$ in terms of a complex cubic in $m$ variables. For $m\ge2$, restricting the cubic to a complex plane gives a real signature on four colors. A further gadget then realizes a hard Boolean problem.

Choose a real algebraic orthonormal basis in which $J$ acts as multiplication by $i$ when we identify consecutive pairs of real coordinates with complex coordinates. Define $E_m\colon\C^m\to\C^{2m}$ by $E_m e_j=(e_{2j-1}+i e_{2j})/\sqrt2$ for $j\in[m]$, using the standard bases in the two spaces. Then
\begin{align*}
E_m^{\mathsf T}E_m=0,~~E_m^{\mathsf T}\overline E_m=I_m.
\end{align*}
The eigenvector and projection identities are
\begin{align*}
JE_m&=-iE_m,~~ J\overline E_m=i\overline E_m,\\
E_m\overline E_m^{\mathsf T}+\overline E_m E_m^{\mathsf T}&=I_{2m}.
\end{align*}
Set $P=(\overline E_m^{\mathsf T})^{\otimes3}F$. Since the mixed eigenspace components vanish, the projection identity recovers $F$ from the complex algebraic cubic $P$ and its conjugate. We obtain
\begin{align*}
F=E_m^{\otimes3}P+\overline E_m^{\otimes3}\overline P.
\end{align*}

The map $x\mapsto E_m^{\mathsf T}x$ is a real-linear bijection from $\R^{2m}$ to $\C^m$. For $a=E_m^{\mathsf T}x$, contraction with $x$ gives the sum of $E_m^{\otimes2}P(a,\cdot,\cdot)$ and its conjugate. The two tensors lie in subspaces with zero intersection, so their sum vanishes precisely when $P(a,\cdot,\cdot)=0$. Thus $F$ is concise if and only if $P$ is concise over $\C$, meaning that the slice map of $P$ is injective. For $m=1$ a rotation absorbs the phase of the coefficient of $P$, giving a harmonic plane. For $m\ge2$, conciseness excludes a pure cube.

The complex normal forms $P_{\mathrm d}$ and $P_{\mathrm r}$ of Lemma~\ref{lem:binary-restriction} both have real coefficients. We use the embedding $E_2$ to turn each form into a real tensor on four colors, its \emph{realification}.

\begin{lemma}[Planar hardness of the two realifications]
\label{lem:hard-realifications}
Set $E=E_2$, and let $P$ be either $P_{\mathrm d}$ or $P_{\mathrm r}$ from Lemma~\ref{lem:binary-restriction}. Define the real algebraic tensor $h$ on four colors by
\begin{align*}
h=E^{\otimes3}P+\overline E^{\otimes3}P.
\end{align*}
Then $\operatorname{Holant}(\{h\}\cup\mathcal U)$ is $\shP$-hard on planar multigraphs for some finite set $\mathcal U$ of real algebraic unaries.
\end{lemma}

\begin{proof}
A complex unary separates the two terms of $h$. For $w\in\C^2$, write $P_w=P(w,\cdot,\cdot)$. Since $E^{\mathsf T}E=0$ and $\overline E^{\mathsf T}E=I$, pinning one leg of $h$ by $Ew$ realizes
\begin{align*}
D=\overline E B\overline E^{\mathsf T},~~
B=P_w.
\end{align*}
For each choice of $P$ we specify below an algebraic vector $w$ and an invertible complex algebraic matrix $S$ with $B=S^{\mathsf T}S$. Put $Q=S^{\otimes3}P$.

Consider an instance over $Q$ and complex algebraic unaries. Replace each occurrence of $Q$ by $h$ and each Boolean unary $v$ by $ES^{-1}v$. Insert $D$ on every edge as in Figure~\ref{fig:realification}. Since $\overline E^{\mathsf T}D=0$, only the term $E^{\otimes3}P$ contributes at each ternary vertex. Between two such vertices we obtain
\begin{align*}
E^{\mathsf T}DE=B=S^{\mathsf T}S.
\end{align*}
The matrix $S^{\mathsf T}S$ gives the required edge contraction for $Q=S^{\otimes3}P$. An edge between a ternary and a unary vertex gives
\begin{align*}
E^{\mathsf T}D ES^{-1}v=BS^{-1}v=S^{\mathsf T}v,
\end{align*}
and an edge between two unary vertices gives
\begin{align*}
(ES^{-1}v)^{\mathsf T}D(ES^{-1}v')
=v^{\mathsf T}S^{-\mathsf T}BS^{-1}v'
=v^{\mathsf T}v'.
\end{align*}
The first contraction identity also covers a loop at a ternary vertex.

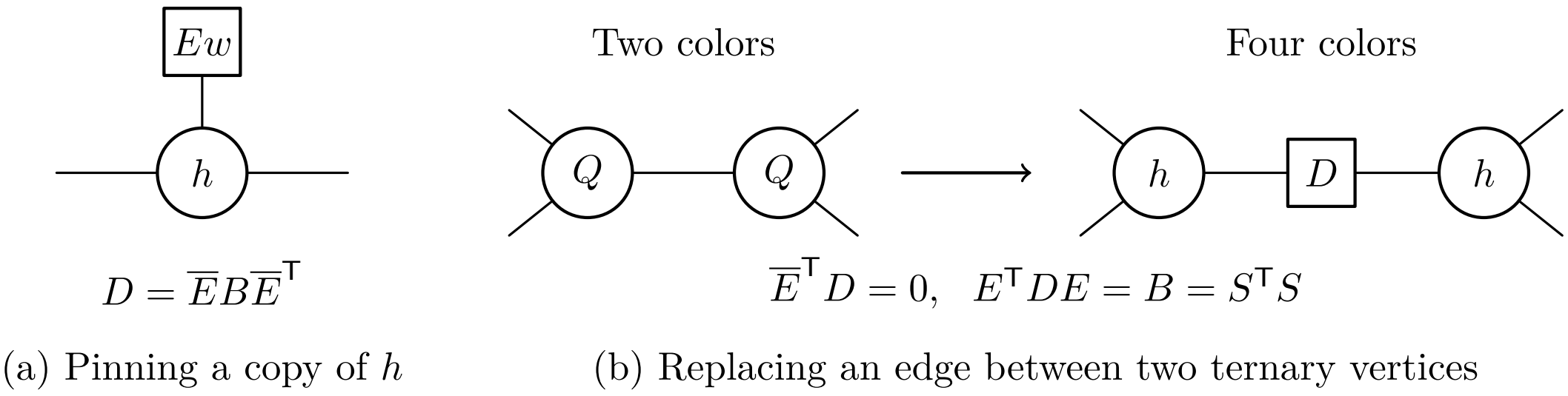
\begin{figure}[htbp]
\centering
\begin{tikzpicture}[holant diagram]
  \begin{scope}[xshift=-5.35cm]
    \node[tensor] (mid) at (0,0) {$h$};
    \node[factor box] (unary) at (0,1.17) {$Ew$};
    \draw (-1.3,0)--(mid)--(1.3,0) (mid)--(unary);
    \node at (0,-.98) {$D=\overline E B\overline E^{\mathsf T}$};
    \node[panel title] at (0,-1.76) {(a) Pinning a copy of $h$};
  \end{scope}
  \begin{scope}[xshift=1.87cm]
    \node[tensor] (q1) at (-3.78,0) {$Q$};
    \node[tensor] (q2) at (-2.07,0) {$Q$};
    \draw (q1)--(q2);
    \node at (-2.925,1.17) {Two colors};
    \draw[->,thick] (-.97,0)--(.18,0);
    \node[tensor] (h1) at (1.32,0) {$h$};
    \node[tensor] (h2) at (4.22,0) {$h$};
    \node[factor box] (d) at (2.77,0) {$D$};
    \draw (h1)--(d)--(h2);
    \node at (2.77,1.17) {Four colors};
    \foreach \v/\x in {q1/-4.48,q2/-1.37,h1/.62,h2/4.92}
      \foreach \y in {-.56,.56} \draw (\v)--(\x,\y);
    \node at (.22,-.98) {$\overline E^{\mathsf T}D=0,~~E^{\mathsf T}DE=B=S^{\mathsf T}S$};
    \node[panel title] at (.22,-1.76) {(b) Replacing an edge between two ternary vertices};
  \end{scope}
\end{tikzpicture}
\caption{The substitution in Lemma~\ref{lem:hard-realifications}. Pinning $h$ by $Ew$ realizes $D$. In (b) the matrix $D$ eliminates the $\overline E^{\otimes3}P$ term at each endpoint. The surviving terms contract through $S^{\mathsf T}S$.}
\label{fig:realification}
\end{figure}

For $P=P_{\mathrm d}$, take
\begin{align*}
w=\begin{pmatrix}1\\0\end{pmatrix},~~
B=\begin{pmatrix}2&1\\1&1\end{pmatrix},~~
S=\begin{pmatrix}\sqrt2&1/\sqrt2\\0&1/\sqrt2\end{pmatrix}.
\end{align*}
Direct multiplication gives $S^{\mathsf T}S=B$ and
\begin{align*}
Sa=\begin{pmatrix}\sqrt2\\0\end{pmatrix},~~
Sb=\begin{pmatrix}3/\sqrt2\\1/\sqrt2\end{pmatrix},~~
Q=\frac{\sqrt2}{4}[35,9,3,1].
\end{align*}
For $q=[35,9,3,1]$, we have $\Delta(q)=24$ and $(q_0+q_2,q_1+q_3)=(38,10)$.

For $P=P_{\mathrm r}$, take
\begin{align*}
w=\begin{pmatrix}1\\1\end{pmatrix},~~
B=\begin{pmatrix}1&1\\1&0\end{pmatrix},~~
S=\begin{pmatrix}1&1\\0&i\end{pmatrix}.
\end{align*}
Again $S^{\mathsf T}S=B$, and now
\begin{align*}
Sa=\begin{pmatrix}1\\0\end{pmatrix},~~
Sb=\begin{pmatrix}1\\i\end{pmatrix},~~
Q=[3,i,0,0].
\end{align*}
For $q=Q$ we obtain $\Delta(q)=1$ and $(q_0+q_2,q_1+q_3)=(3,i)$. Thus Lemma~\ref{lem:boolean-hardness} supplies a finite unary witness in both cases. The pin $Ew$ and the transformed unaries form a finite set of complex algebraic unaries. Since both choices of $P$ are concise, so are their realifications $h$. Corollary~\ref{lem:finite-palette} therefore replaces the complex pins by finitely many real algebraic unaries. All replacements preserve planarity.
\end{proof}

\begin{proposition}[Hardness in the presence of a complex structure]
\label{prop:complex-branch-hardness}
Let $F$ be a concise real algebraic tensor whose slices act irreducibly on a real space of dimension $2m$. Suppose $\E$ is the centralizer of an orthogonal complex structure. If $m\ge2$, then a fixed finite set of real algebraic unaries makes the Holant problem for $F$ $\shP$-hard on planar multigraphs.
\end{proposition}

\begin{proof}
The complex cubic $P$ in the preceding decomposition is not a pure cube. By Lemma~\ref{lem:binary-restriction}, choose a complex algebraic rank-two map $R\colon\C^2\to\C^m$ such that $(R^{\mathsf T})^{\otimes3}P$ is exactly $P_{\mathrm d}$ or $P_{\mathrm r}$. Form the realification $R_{\R}\colon\R^4\to\R^{2m}$ by replacing each entry $a+ib$ by the real block $\left(\begin{smallmatrix}a&-b\\b&a\end{smallmatrix}\right)$. By the definition of $E_m$,
\begin{align*}
E_m^{\mathsf T}R_{\R}=R E_2^{\mathsf T},~~
R_{\R}^{\mathsf T}E_m=E_2R^{\mathsf T}.
\end{align*}
Thus the real restriction is
\begin{align*}
h=(R_{\R}^{\mathsf T})^{\otimes3}F
&=E_2^{\otimes3}(R^{\mathsf T})^{\otimes3}P
+\overline E_2^{\otimes3}(\overline R^{\mathsf T})^{\otimes3}\overline P,
\end{align*}
which is one of the two signatures in Lemma~\ref{lem:hard-realifications}.

Since $R_{\R}$ intertwines the two complex structures, $B_R=R_{\R}R_{\R}^{\mathsf T}$ commutes with $J$ in the adapted basis. Let $O$ have the adapted basis vectors as columns. In the original coordinates the restriction map is $O R_{\R}$, and the edge matrix $O B_R O^{\mathsf T}$ belongs to the even slice algebra of $F$.

Apply the edge replacement from the proof of Proposition~\ref{prop:real-full-hardness} with $O R_{\R}$ in place of $R$. The images of the unary witness for $h$ are real algebraic. Theorem~\ref{thm:interpolation} in the original coordinates eliminates $O B_R O^{\mathsf T}$ and introduces only finitely many rational pins. Both steps preserve planarity.
\end{proof}

\subsection{Completion of the ternary classification}
\label{sec:single-completion}

\begin{proof}[Proof of Theorem~\ref{thm:main} for algebraic inputs]
Decompose $F$ by Lemma~\ref{lem:orthogonal-split} into unused directions and nonzero concise summands on which the slices act irreducibly. Choose real algebraic orthonormal bases for the summands. By Lemma~\ref{lem:even-algebra-dichotomy}, each summand has either the full even algebra or the centralizer of an orthogonal complex structure. A one-dimensional summand is a line cube, and a summand of complex dimension one is a harmonic plane.

If $F\in\mathcal C_d$, Proposition~\ref{prop:tractability} gives the algorithm over a fixed finite extension of the input number field. A fixed rational linear map converts the answer back to the input field.

If $F\notin\mathcal C_d$, some summand is neither a line cube nor a harmonic plane. Proposition~\ref{prop:real-full-hardness} or Proposition~\ref{prop:complex-branch-hardness} gives a planar hardness reduction for that summand. Lemma~\ref{lem:orthogonal-split} lifts the reduction to $F$ while preserving planarity and finiteness of the unary witness. The resulting unaries are real algebraic, and their entries together with those of $F$ generate a fixed real number field. Theorem~\ref{thm:interpolation} bounds both the query size and the answer length by polynomials.

Appendix~\ref{app:recognition} proves the matrix characterizations. Section~\ref{sec:realweights} completes the theorem for arbitrary real weights.
\end{proof}

\section{Signature families}\label{sec:compat}

Suppose two real symmetric cubics $F,G$ each pass the test in Theorem~\ref{thm:main}. Their decompositions can use different lines and planes. What determines the complexity of $\Hol(F,G)$? We show that it suffices to examine a single edge joining $F$ and $G$. Applying this pair criterion to ternary contractions then lets us characterize tractability in higher arities.

The four-color example in the introduction shows why larger families require a joint test. For a finite family we reduce the path test to a finite list of interactions and check their support relations for balance. For infinite families we use a bounded number of representative frames to keep the constraint domain finite.

Throughout this section $d\ge2$. We use conjugation-compatible frames and choose algebraic frames and coefficients for tensors with real algebraic entries. We prove hardness first for algebraic signatures and extend the reductions to real weights in Section~\ref{sec:realweights}.

\subsection{The interaction between two frames}

Suppose $F=\sum_{i\in I_F} a_i u_i^{\otimes k}$ and $G=\sum_{j\in I_G} b_j v_j^{\otimes \ell}$ are unitary decompositions, with $k,\ell\ge3$. An edge joining $F$ and $G$ gives the matrix
\begin{align*}
 W=U_F^{\mathsf T}U_G=(u_i^{\mathsf T}v_j)_{i\in I_F,j\in I_G}.
\end{align*}
\paragraph{Uniqueness of the directions.}
The directions in a unitary decomposition are unique up to permutation and phase~\cite{BDHR}. Section~\ref{sec:realweights} also requires uniqueness of the lines when the directions are merely linearly independent. To prove it, extend the $u_i$ to a basis and contract all but two legs of $F$. Using the $i$th dual basis covector on every contracted leg isolates $a_i u_i u_i^{\mathsf T}$. Thus the contractions span exactly the space generated by the $u_i u_i^{\mathsf T}$. In the chosen basis these tensors are diagonal, so the only rank-one elements of the span are nonzero multiples of the individual $u_i u_i^{\mathsf T}$. Their column spaces recover the lines.

For a real tensor, conjugation permutes these lines. Choose a real unit vector on each fixed line and conjugate unit vectors on each pair of exchanged lines. By uniqueness of the coefficients, the resulting frame is conjugation-compatible as required in Section~\ref{sec:family-criterion}. For algebraic input, these conditions on the vectors and coefficients are polynomial in their real and imaginary parts, so transfer for real closed fields gives an algebraic choice. Column permutations and nonzero rescalings of the frames act on the rows or columns of $W$ and preserve the block-rank-one test.

For real cubics, unitary decomposability is equivalent to membership in $\mathcal C_d$. To see this, absorb the coefficients into the vectors and write $F=\sum_i w_i^{\otimes3}$. Uniqueness makes conjugation permute these rank-one summands. If conjugation fixes a summand, a suitable cube root of unity makes its vector real. A conjugate pair has the form $w^{\otimes3}+\bar w^{\otimes3}$, and Hermitian orthogonality gives $w^{\mathsf T}w=0$. Thus the real and imaginary parts of $w$ are orthogonal and have equal norm, giving a harmonic block on their real plane. Distinct conjugation orbits span orthogonal real subspaces. Conversely, every line block and harmonic block has such a unitary decomposition.

For two unitarily decomposable signatures, the ranks on the support components of $W$ determine their joint complexity.

\begin{theorem}[Compatibility of two signatures]\label{pair:thm}
Let $F,G$ be real symmetric signatures on the fixed domain $[d]$, of arities $k,\ell\ge3$, in the prescribed field model. If both tensors are unitarily decomposable and $W=U_F^{\mathsf T}U_G$ is block-rank-one, then $\Hol(F,G)$ is polynomial-time computable. In every other case, $\shP$-hardness holds with a fixed finite set of real algebraic unaries.
\end{theorem}

We give the evaluation algorithm for all $k,\ell\ge3$. For hardness we first treat two cubics, since pinning one leg then gives a binary signature. Lemma~\ref{pair:lift} handles the passage to higher arities.

\paragraph{Evaluation.}
Write each occurrence of $F$ or $G$ as a sum of rank-one tensors. Give state $i$ at an $F$ vertex initial weight $a_i$ and state $j$ at a $G$ vertex initial weight $b_j$. On an edge between two $F$ vertices the state $i$ at one end forces $\bar i$ at the other, since $u_i^{\mathsf T} u_{i'}=\delta_{\bar i,i'}$. The analogous rule holds for $G$. A \emph{mixed edge}, joining $F$ to $G$, has weight $W_{ij}$, and conjugation permutes the support components since $W_{\bar i,\bar j}=\overline{W_{ij}}$.

For each unary leaf $x$, multiply the weight of the adjacent state by $u_i^{\mathsf T}x$ at $F$ or by $v_j^{\mathsf T}x$ at $G$. Evaluate components consisting of two unary vertices directly. In a connected component with a mixed edge, choose a support block for one such edge. Each active row or column belongs to just one block. Thus crossing a mixed edge preserves the block label, while crossing an edge with equal endpoint types conjugates it. The initial choice determines a block at every vertex or gives a contradiction on a cycle. A state indexing a zero row or column cannot contribute. From its vertex a path through vertices of the same type leads to a mixed edge, and conjugation preserves zero rows and columns.

For a consistent choice, restrict each vertex to the states of its assigned block. Factor the weight of each mixed edge into a row factor and a column factor, absorb both factors at the endpoints and delete the edge. In each remaining component the state at one vertex determines all the other states. Enumerate at most $d$ choices, checking all edges including loops. Multiply the component sums and sum over the initial blocks. For a component without mixed edges, state propagation alone suffices. The products contain only linearly many input factors, and the number of states per sum is bounded.

\paragraph{Hardness for two cubics.}
If either cubic fails the single-signature test, Theorem~\ref{thm:main} gives hardness. Otherwise we use the states of each cubic as the possible values of a variable. To simulate a variable that appears in several constraints, we must force all its occurrences to choose the same state. We give the construction for several sorts so that it also applies to larger families.

\Needspace{11\baselineskip}
\begin{lemma}[Simulating weighted networks on frame indices]\label{pair:simulation}
Fix finitely many nonzero real algebraic cubics, each with a unitary decomposition and an algebraic conjugation-compatible frame. Each variable has the sort of one of the cubics and takes a value in its state set. Represent each occurrence by a port carrying the frame column indexed by that value. An interaction joins two ports by a gadget from a fixed finite list of real algebraic binary gadgets, possibly including a single edge. The network value is the sum, over all assignments of states to variables, of the product of all interaction and unary weights.

For any fixed finite list of complex algebraic unary weights on the states, evaluating such networks reduces in polynomial time to Holant with the given cubics, the signatures of the gadgets and finitely many real algebraic unaries. The reduction also allows the entrywise conjugates of the interactions.
\end{lemma}

\begin{proof}
Consider a sort with cubic $F=\sum_{i\in I_F}a_i u_i^{\otimes3}$. Pinning one leg by a real algebraic unary realizes any matrix
\begin{align*}
 S(q)=\sum_i q_i u_i u_i^{\mathsf T}
\end{align*}
for algebraic coefficients $q_i$ satisfying $q_{\bar i}=\overline{q_i}$. Indeed, the unary $\sum_i(q_i/a_i)\overline{u_i}$ is real and has the required bilinear pairings. Let $\mathbf 1$ be the all-ones vector indexed by $I_F$ and put $J_F=S(\mathbf 1)$, so $J_F u_i=u_{\bar i}$. The product $D(q)=S(q)J_F$ sends $u_i$ to $q_i u_i$. Applying $D((1/a_i)_i)$ to one leg of $F$ realizes the normalized tensor $\widehat F=\sum_i u_i^{\otimes3}$.

Joining two normalized vertices through $J_F$ equates their indices, since $u_i^{\mathsf T} J_F u_j=\delta_{ij}$. A tree of $k-2$ copies of $\widehat F$ thus realizes $\sum_i u_i^{\otimes k}$ for $k\ge3$. Figure~\ref{fig:state-gadgets}(a) shows the case $k=5$. For $k=2$ use $J_F$ and for $k=1$ use $\sum_i u_i$. An isolated variable can be summed directly. For ports of sorts $F,G$, a binary matrix $B$ gives $M=U_F^{\mathsf T} B U_G$. Its entrywise conjugate is obtained by inserting $J_F$ and $J_G$ on the respective ports, since $B$ is real.

To simulate a complex algebraic weight vector $z$, reserve one extra leg for each occurrence of the weight. For the states of the given sort, choose multiplicatively independent algebraic numbers $\lambda_i$ satisfying $\lambda_{\bar i}=\overline{\lambda_i}$. For each exchanged pair of indices take two nonassociate conjugate Gaussian primes above a fresh rational prime congruent to $1$ modulo $4$. For the fixed indices use distinct rational primes congruent to $3$ modulo $4$. Unique factorization in the Gaussian integers gives independence.

\Needspace{5\baselineskip}
Orient a chain of $p$ copies of $D(\lambda)$ to act on the column $u_i$ at the extra leg. Closing the other end with the real unary $\sum_j u_j$ gives
\begin{align*}
 \Bigl(\sum_j u_j\Bigr)^{\mathsf T} D(\lambda)^p u_i
 &=\lambda_i^p\sum_j\delta_{\bar j,i}=\lambda_i^p~~(p\ge0).
\end{align*}

Suppose $z$ occurs $m$ times. Group assignments by the vector $\alpha$ whose entry $\alpha_i$ counts how many of these occurrences receive state $i$. Thus $\sum_i\alpha_i=m$. Replacing every occurrence of $z$ by the chain multiplies the contribution of group $\alpha$ by $(\prod_i\lambda_i^{\alpha_i})^p$ in place of $\prod_i z_i^{\alpha_i}$. Multiplicative independence makes the exponential bases distinct. Taking consecutive values of $p$ starting at zero gives an invertible Vandermonde system of dimension $\binom{m+|I_F|-1}{|I_F|-1}$. Recover the grouped coefficients and multiply them by $\prod_i z_i^{\alpha_i}$ to insert the desired weight. For several sorts and weight types, take the Cartesian product of their interpolation grids. The number of types is fixed, so the grid size and the chain lengths are polynomial in the input size. A fixed finite collection of pins implements all chains. Each Vandermonde entry $\prod_i\lambda_i^{p\alpha_i}$ is a product of $mp$ factors from a fixed set of algebraic numbers, so its bit length is polynomial. We solve the systems exactly over a fixed number field.
\end{proof}

With these variable and unary gadgets available, a single interaction failing block rank one yields a hard Boolean restriction.

\begin{lemma}\label{pair:matrix}
Suppose an interaction $M$ in Lemma~\ref{pair:simulation} fails the block-rank-one test. Then evaluating networks with this interaction and its conjugate is $\shP$-hard with a finite set of index weights, even when the two ports have the same sort.
\end{lemma}

\begin{proof}
By the row characterization of block rank one, $M$ has two linearly independent rows with nonzero entries in a common column. Take this as the first column and choose a second so that the resulting $2\times2$ submatrix $N$ is nonsingular. Use the unary indicators from Lemma~\ref{pair:simulation} to restrict the variables to the selected rows or columns.

Between two row variables insert a column variable with weight $(1,\tau)$, where $\tau$ is a positive rational number. Use $N$ on one edge and $\overline N$ on the other. Summing over the column variable gives the Hermitian matrix $T=N\operatorname{diag}(1,\tau)N^*$. The matrix $T$ is positive definite. The off-diagonal entry is affine in $\tau$ with nonzero constant term, since both entries of the first column of $N$ are nonzero. We can thus choose $\tau$ to avoid the single possible root. Place two such paths in parallel, conjugating the interactions on the second path as in Figure~\ref{fig:state-gadgets}(b). Summing over the two internal variables separately gives a real symmetric matrix $K$ with entries $K_{ab}=|T_{ab}|^2$. All entries of $K$ are positive, and
\begin{align*}
 \det K=(T_{11}T_{22})^2-|T_{12}|^4>0.
\end{align*}

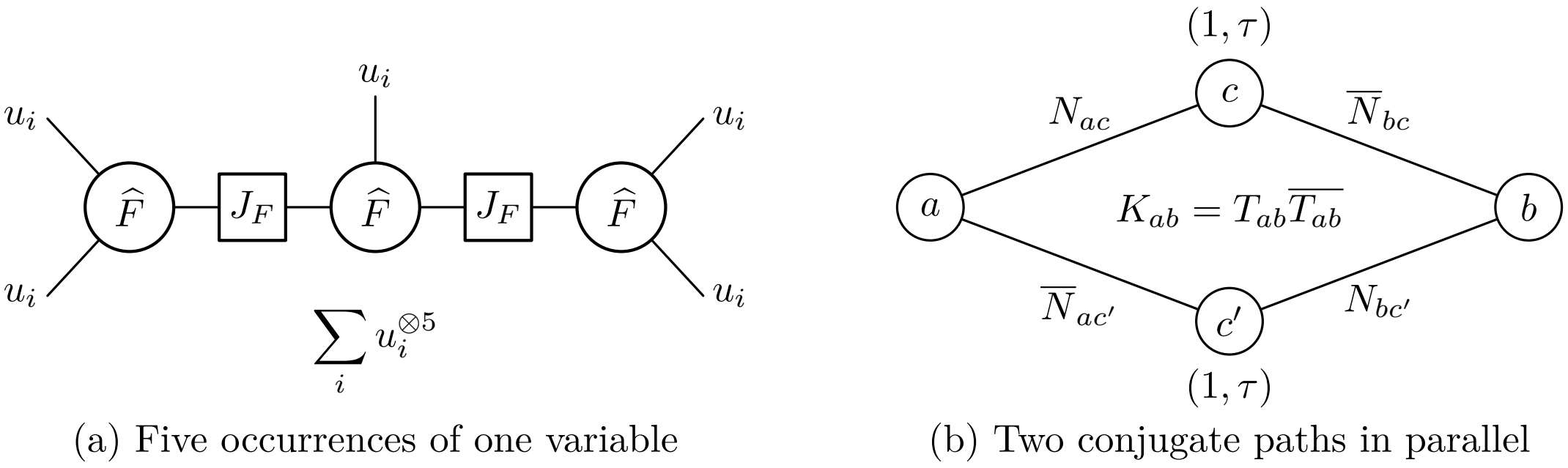
\begin{figure}[htbp]
\centering
\begin{tikzpicture}[holant diagram]
  \begin{scope}[xshift=-3.83cm]
    \foreach \i/\x in {1/-2.22,2/0,3/2.22}
      \node[tensor] (f\i) at (\x,0) {$\widehat F$};
    \node[factor box] (j1) at (-1.11,0) {$J_F$};
    \node[factor box] (j2) at ( 1.11,0) {$J_F$};
    \draw (f1)--(j1)--(f2)--(j2)--(f3);
    \foreach \y in {-.8,.8} {
      \draw (f1)--(-2.96,\y) node[left] {$u_i$};
      \draw (f3)--( 2.96,\y) node[right] {$u_i$};
    }
    \draw (f2)--(0,1.0) node[above] {$u_i$};
    \node at (0,-1.30) {$\displaystyle\sum_i u_i^{\otimes5}$};
    \node[panel title] at (0,-2.12) {(a) Five occurrences of one variable};
  \end{scope}
  \begin{scope}[xshift=3.88cm]
    \node[state node] (a) at (-2.70,0) {$a$};
    \node[state node] (b) at ( 2.70,0) {$b$};
    \node[state node] (c) at (0, 1.03) {$c$};
    \node[state node] (cp) at (0,-1.03) {$c'$};
    \draw (a)--node[above=3pt] {$N_{ac}$} (c)
             --node[above=3pt] {$\overline N_{bc}$} (b);
    \draw (a)--node[below=3pt] {$\overline N_{ac'}$} (cp)
             --node[below=3pt] {$N_{bc'}$} (b);
    \node[above=1pt] at (c.north) {$(1,\tau)$};
    \node[below=1pt] at (cp.south) {$(1,\tau)$};
    \node at (0,0) {$K_{ab}=T_{ab}\overline{T_{ab}}$};
    \node[panel title] at (0,-2.12) {(b) Two conjugate paths in parallel};
  \end{scope}
\end{tikzpicture}
\caption{From signatures to interactions on states. In (a) each $J_F$ forces the two adjacent indices to agree. In (b) the paths share the row states $a,b$. Summing over the column states $c,c'$ independently with weights $(1,\tau)$ gives $T_{ab}$ on the upper path and $\overline{T_{ab}}$ on the lower path.}
\label{fig:state-gadgets}
\end{figure}

Take the positive definite square root $S$ of $K$. Its columns $s_1,s_2$ are independent real algebraic vectors with $s_1^{\mathsf T}s_2=K_{12}>0$. Consider the Boolean cubic $h=s_1^{\otimes3}+s_2^{\otimes3}$. A real algebraic orthogonal change of coordinates takes the two vectors to $(r,0)^{\mathsf T}$ and $(s,t)^{\mathsf T}$, where $r,s>0$ and $t\ne0$. In these coordinates the signature of $h$ is
\begin{align*}
q=[r^3+s^3,s^2t,st^2,t^3],~~
\Delta(q)=r^3st^2\ne0,~~ q_1+q_3=t(s^2+t^2)\ne0.
\end{align*}
Lemma~\ref{lem:boolean-hardness} gives hardness with finitely many complex algebraic unaries. Transform these unaries back to obtain a finite witness for $h$. Expanding each $h$ vertex gives a row variable with two possible values. Each internal edge, including a loop, has weight $K_{ab}$ for endpoint states $a,b$. A unary $v$ contributes $s_a^{\mathsf T}v$ at state $a$. Evaluate edges joining two unaries directly. Lemma~\ref{pair:simulation} implements the finitely many required index weights using finitely many real algebraic pins.
\end{proof}

\subsection{Ternary contractions of higher-arity signatures}

Attaching $k-3$ unaries to a signature of arity $k$ produces a cubic. A hard contraction or a hard pair of contractions immediately gives hardness for the original signature. What if every pair passes the test? Cai and Ihm used compatibility of ternary contractions on a three-element domain~\cite{CaiIhm2025}. In every dimension we can choose a contraction near which the directions of the individual cubes remain fixed as the pins vary.

\begin{lemma}[Lifting compatible ternary decompositions]\label{pair:lift}
Let $H\in\Sym^k(\R^d)$ be real algebraic with $k\ge4$. For a tuple $p$ of $k-3$ real algebraic unaries let $T(p)$ denote the ternary tensor obtained by attaching the pins in $p$. Suppose each $T(p)$ is unitarily decomposable and each pair $T(p),T(q)$ satisfies the block-rank-one test. Then $H$ is unitarily decomposable.
\end{lemma}

\begin{proof}
Arrange $T(p)$ as a matrix with one tensor index labeling rows and the other two labeling columns. Its rank is the \emph{flattening rank} of $T(p)$. Let $r$ be its maximum over all real algebraic pin tuples $p$. For a unitarily decomposable tensor, this rank equals the number of nonzero summands. If $r=0$, multilinearity gives $H=0$. Otherwise choose a real algebraic tuple $p_0$ attaining rank $r$. A nonzero $r\times r$ minor ensures rank $r$ for algebraic tuples in a small open box around $p_0$.

Choose disjoint projective neighborhoods of the $r$ lines of $T(p_0)$. After shrinking the box, each neighborhood contains exactly one line of $T(p)$ for every real algebraic tuple $p$ in the box. Indeed, consider any sequence of algebraic tuples tending to $p_0$. The rank-one tensors formed from the frame columns are orthonormal, so the sum of the squared moduli of the coefficients equals the squared tensor norm. The coefficients are bounded, and the orthonormal frames lie in a compact space. Any convergent subsequence of frames and coefficients gives a decomposition at $p_0$. All $r$ limiting coefficients are nonzero by the flattening rank at $p_0$. Uniqueness of the lines proves the asserted matching.

Write $u_i(p)$ for unit representatives with these labels. For any two real algebraic tuples $p,q$ in a sufficiently small box, the cross-Gram matrix $(u_i(p)^*u_j(q))_{ij}$ is invertible and has nonzero diagonal entries. Indeed, we can make the two frames uniformly close to the frame at $p_0$ by adjusting column phases. Since each cubic is real, the cross-Gram matrix differs from the bilinear interaction matrix only by a row permutation and row phases. By hypothesis the interaction is block-rank-one, so the cross-Gram matrix is as well. Each support block contributes one to the rank. Hence every invertible block-rank-one matrix is \emph{monomial}, meaning that each row and column contains exactly one nonzero entry. Here these entries lie on the diagonal. In particular $u_i(p)^*u_j(q)=0$ for $i\ne j$ throughout the box.

Let $V_i$ be the complex span of the $i$th lines over all algebraic tuples in the box. The spaces $V_i$ are mutually orthogonal for the Hermitian inner product. Fix $i$. The orthogonal projection onto $\Sym^3(V_i)$ retains precisely the nonzero $i$th cube of each $T(p)$. If two tuples differ in just one pin, the projected cubic at their midpoint is the average of the two projected cubics by multilinearity. The projected cubic at the midpoint has flattening rank one, whereas a sum of two nonzero cubes on distinct lines has flattening rank two. Hence the two endpoint lines agree. Changing one pin at a time within the box shows that the $i$th line is fixed throughout.

Every contraction $T(p)$ at a real algebraic tuple in the box therefore lies in the span of the $u_i(p_0)^{\otimes3}$. Membership in this span is given by linear equations in $T(p)$ and hence by polynomial equations in the pins. The real algebraic tuples in the box are Zariski dense, so the equations hold for all complex pins. Complete the $u_i(p_0)$ to a basis. Consider a coefficient of $H$ with an index outside the first $r$ directions or with two distinct indices. By symmetry we can leave three indices exhibiting this property free and contract the other legs against dual basis covectors. The resulting cubic lies in the span of the fixed cubes, so the coefficient vanishes. Thus $H$ is a linear combination of the $u_i(p_0)^{\otimes k}$.
\end{proof}

\begin{proof}[Proof of Theorem~\ref{pair:thm} for algebraic inputs]
For cubics, Theorem~\ref{thm:main} and Lemmas~\ref{pair:simulation} and~\ref{pair:matrix} prove hardness in all the stated cases. If a higher-arity tensor fails to be unitarily decomposable, Lemma~\ref{pair:lift} gives one hard algebraic ternary contraction or two algebraic contractions forming a hard pair. Replacing each occurrence of a contraction by the original tensor with its fixed pins lifts the reduction and keeps the unary witness finite.

It remains to handle a pair of unitarily decomposable tensors for which $W$ fails the test. For each member of arity $k>3$, choose a rational vector $x$ with $u_i^{\mathsf T}x\ne0$ for every frame column $u_i$. Such vectors exist since the excluded vectors lie in finitely many proper subspaces. Contracting $k-3$ legs with $x$ retains every direction. Keeping each ternary member unchanged gives a pair of cubics with the same interaction matrix, so the cubic case gives hardness.
\end{proof}

Taking a single signature gives the following dichotomy in all arities at least three.

\Needspace{6\baselineskip}
\begin{corollary}[A single signature of arbitrary arity]\label{fam:single-arity}
Fix $d\ge1$ and $k\ge3$. Let $H$ be a real symmetric signature on $[d]$ of arity $k$. If $H$ is unitarily decomposable, then $\Hol(H)$ is polynomial-time computable over every fixed presented input field. Otherwise $\shP$-hardness holds with a fixed finite set of real algebraic unaries in the prescribed field model.
\end{corollary}

\begin{proof}[Proof for algebraic inputs]
A unitary decomposition gives the state propagation algorithm of Theorem~\ref{pair:thm} with a single sort. If $H$ is not unitarily decomposable, Theorem~\ref{thm:main} or Lemma~\ref{pair:lift} yields a hard ternary contraction or a hard pair of contractions. All pins are fixed and real algebraic. The case $d=1$ is immediate.
\end{proof}

For a pair of signatures the support blocks of a single matrix control all mixed edges. In a larger family, two edges can impose different partitions of the states at their common vertex. The interaction across an edge also changes when we insert binary signatures along it. We first reduce the test for all binary paths to a finite search.

\subsection{Binary paths}

Let a binary path with product $B$ join two signatures $H,G$ of arity at least three. Its interaction is $U_H^{\mathsf T}B U_G$. Reversing the path transposes this matrix. To apply Lemma~\ref{pair:matrix}, first contract higher-arity endpoints to cubics while retaining all directions, as in the proof of Theorem~\ref{pair:thm}. Lemma~\ref{pair:simulation} now supplies the conjugate interaction, since $B$ is real. Thus a single word failing the block-rank-one test gives a finite hardness witness, even if both endpoints have the same sort.

Even one generator gives words of unbounded length. We need to detect any failure of block rank one and, if all words pass, recover their supports up to unary restrictions. Both tasks reduce to testing whether certain polynomials in the entries of $B$ vanish. The monomial vector $v(B)$ from Section~\ref{sec:family-criterion} has length $L_d=\binom{d^2+2d}{2d}$, independent of the number of generators.

\begin{lemma}[Testing path interactions with bounded-length words]\label{fam:words}
From finitely many binary generators we can select at most $L_d$ words of length at most $L_d-1$, including the empty word, with the following property. Fix two frames $U,U'$ with at most $d$ columns each. If $U^{\mathsf T} B U'$ is block-rank-one for every selected product $B$, then it is block-rank-one for every word product $B$. Under the same hypothesis, for each nonzero interaction $M=U^{\mathsf T} B U'$ we can choose a selected product $B'$ and scalars $\rho_i,\sigma_j$ such that, for $R=\operatorname{supp}(U^{\mathsf T}B'U')$,
\begin{align*}
M_{ij}=\rho_i\,\mathbf 1_R(i,j)\,\sigma_j.
\end{align*}
The same list works for every pair of frames.
\end{lemma}

\begin{proof}
Use the word search in Step~2 of Section~\ref{sec:family-criterion}. Right multiplication $B\mapsto BA$ by a fixed generator $A$ induces a linear map on monomial vectors. At termination the span of the retained vectors is invariant under all these maps and contains $v(I_d)$, hence also $v(B)$ for every word. The dimension bound limits the list to $L_d$ words. Since each nonempty retained word has a retained parent, its length is at most $L_d-1$. In particular, any polynomial of degree at most $2d$ in the entries of $B$ that is nonzero on one word is nonzero on a retained word, even for complex coefficients.

Write $W=U^{\mathsf T} B U'$. As in Lemma~\ref{pair:matrix}, failure of block rank one gives independent rows $i,i'$ that are nonzero in a common column $j$. Their minor on $j$ and some column $\ell$ is nonzero. The product of this minor with $W_{ij}W_{i'j}$ has degree four in $B$ and witnesses the same failure wherever it is nonzero. Since $4\le2d$, a failure would occur on a retained word.

For the second assertion, we only need to preserve the support on the active rows and columns of $M$. Figure~\ref{fig:retained-support} illustrates the argument for two blocks. Suppose $M$ has $b$ nonzero blocks. In each block choose a spanning tree of its bipartite support and select one row and one column. Take the product of the entries of $W$ on the tree edges and multiply by the minor on the selected rows and columns, ordered by block. At $W=M$ the determinant is a product of $b$ nonzero entries. With $s$ active rows and $t$ active columns, the trees have $s+t-b$ edges in all, so the total degree is $s+t\le2d$. Thus the polynomial is nonzero on some retained word.

\begin{figure}[htbp]
\centering
\begin{tikzpicture}[holant diagram,
  index/.style={circle,draw,fill=white,minimum size=3.1mm,inner sep=0pt},
  chosen/.style={index,fill=black}]
  \foreach \p/\offset in {1/-5.05,2/0,3/5.05} {
    \begin{scope}[xshift=\offset cm]
      \foreach \i/\y in {1/1.44,2/.84,3/0,4/-.84,5/-1.44} {
        \node[index] (r\i) at (-1.10,\y) {};
        \node[index] (c\i) at ( 1.10,\y) {};
        \node[left=2pt]  at (r\i.west) {$r_{\i}$};
        \node[right=2pt] at (c\i.east) {$c_{\i}$};
      }
      \ifnum\p=3
        \draw[dashed] (r3)--(c1) (r3)--(c2) (r4)--(c3) (r5)--(c3);
      \fi
      \ifnum\p=2
        \foreach \i in {1,5} {
          \node[chosen] at (r\i) {};
          \node[chosen] at (c\i) {};
        }
      \else
        \draw (r1)--(c2) (r5)--(c4);
      \fi
      \draw (r1)--(c1) (r2)--(c1) (r2)--(c2)
            (r4)--(c4) (r4)--(c5) (r5)--(c5);
    \end{scope}
  }
  \node[panel title] at (-5.05,-2.13) {(a) Support of $M$};
  \node[panel title] at (0,-2.13) {(b) Spanning trees};
  \node[panel title] at (5.05,-2.13) {(c) Retained support $R$};
\end{tikzpicture}
\caption{Preserving the two blocks in (a). The trees in (b) keep each block connected. The minor selected by the filled vertices stays nonzero, so the blocks cannot merge. Setting $\rho_3=\sigma_3=0$ removes the dashed edges in (c) because row $r_3$ and column $c_3$ were inactive in (a).}
\label{fig:retained-support}
\end{figure}
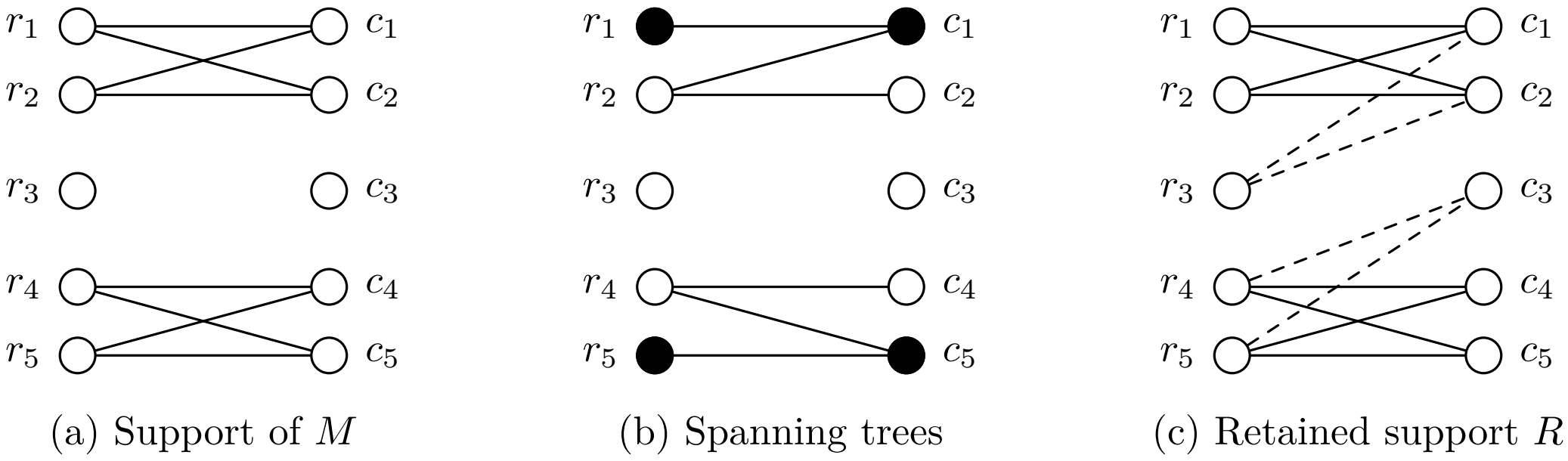

The retained interaction is block-rank-one, so each support component containing a tree contains the entire rectangle spanned by that tree. If two old blocks lay in the same component, the selected rows would be proportional and the determinant would vanish. Hence the new support $R$ agrees with the support of $M$ on the active rows and columns of $M$. Factor each nonzero block of $M$ into a column vector times a row vector. Since different blocks use disjoint sets of rows and columns, these factors define $\rho_i$ and $\sigma_j$ on all active indices. Setting the factors to zero on inactive indices removes any extra edges of $R$ and gives the claimed identity.
\end{proof}

\subsection{Joint compatibility and unary weights}
\label{sec:balance}

Once all paths pass the rank test, Lemma~\ref{fam:words} leaves us with unary factors and a finite set of support relations. To test these relations jointly, we use the following dichotomy for rational weights.

\begin{theorem}[Cai, Chen and Lu~\cite{CCLnonnegccc,CCLnonneg}]\label{thm:ccl}
Let $\Gamma$ be a finite language of nonnegative rational-valued functions on a finite domain. If $\Gamma$ is balanced, then $\#\mathrm{CSP}(\Gamma)$ is computable in polynomial time. Otherwise it is $\shP$-hard.
\end{theorem}

Two questions remain. Which unary functions suffice to test balance? If the test succeeds, how do we handle complex weights that vary from vertex to vertex?

\paragraph{Testing balance with distinct primes.}
Chen et al.~\cite{CDGJLMRstacs,CDGJLMR} show that all $\{1,2\}$-valued unaries together suffice to test balance with arbitrary nonnegative rational unaries. We adapt the polynomial argument of \href{https://arxiv.org/pdf/1208.1783\#page=25}{Lemma~48} in their full version by encoding the exponents of a monomial in the prime factorization of one integer.

\begin{lemma}\label{fam:prime}
Let $\mathcal R$ be a finite set of relations on a finite domain $D_\Gamma$ and let $\pi\colon D_\Gamma\to\mathbb N$ take distinct prime values. If the indicators of the relations in $\mathcal R$ together with $\pi$ are balanced, then the language remains balanced upon adding arbitrary nonnegative rational unary functions.
\end{lemma}

\begin{proof}
Fix an instance of the relations in $\mathcal R$ and put a positive rational weight $\lambda_j(a)$ on each value $a$ of variable $j$. A marginal entry is nonzero exactly when the partial assignment has a satisfying completion. The support is therefore independent of the positive weights. At unit weights, balance makes this support a union of rectangles with disjoint row sets and disjoint column sets.

On each rectangle the two-by-two minors are polynomials in the weights. Each minor vanishes whenever $\lambda_j(a)=\pi(a)^{m_j}$ for nonnegative integers $m_j$, since this amounts to adding $m_j$ copies of $\pi$ at variable $j$. To see that the points $(\pi(a)^m)_{a\in D_\Gamma}$ are Zariski dense, evaluate a polynomial along this sequence. Distinct monomials yield distinct exponential bases by unique prime factorization. If the evaluations vanish for all $m\ge0$, a Vandermonde system forces every coefficient to vanish. Varying the $m_j$ independently gives density in the product of the table spaces. Hence all these minors vanish identically. Even when some weights vanish, every original rectangle has rank at most one, and entries outside the rectangles remain zero. The nonzero entries of a rank-one matrix form a rectangle, proving balance.
\end{proof}

\paragraph{Uniform evaluation with input unary tables.}
Theorem~\ref{thm:ccl} concerns a fixed language. After path contraction the unary tables are part of the input. We first express the algorithm of Cai, Chen and Lu~\cite{CCLnonnegccc,CCLnonneg} in terms of conditional probabilities and bound the bit cost for positive rational tables. Interpolation then lets us handle cancellations.

\begin{lemma}\label{fam:fields}
Let $\mathcal R$ and $\pi$ satisfy the balance hypothesis of Lemma~\ref{fam:prime}. Fix a finitely generated subfield $L\subseteq\C$ with the presentation of Section~\ref{sec:model}. We can evaluate an instance over $\mathcal R$ with an $L$-valued unary table at each variable in polynomial bit time, uniformly over the input tables.
\end{lemma}

\begin{proof}
\emph{Positive rational weights.} Number the variables from $1$ to $n$, write $\lambda_j$ for the table at variable $j$, and let $S\subseteq D_\Gamma^n$ be the set of satisfying assignments of the relations. By Lemma~\ref{fam:prime}, all marginals are block-rank-one. In particular, at unit weights their supports are unions of rectangles with disjoint row sets and disjoint column sets. Thus the relational language is \emph{strongly rectangular}.

We use the succinct representation of $S$ due to Dyer and Richerby~\cite{DRstoc,DR2013}, in the form given by Cai, Chen and Lu~\cite{CCLnonneg} in \href{https://pages.cs.wisc.edu/~jyc/papers/weighted-CSP.pdf\#page=7}{Lemma~4} of their manuscript. For each position $j$, the algorithm partitions the feasible values into classes according to whether they share a feasible prefix of length $j-1$. For each class $A$ it finds one common prefix $u$ and, for every $a\in A$, a full completion $y^a$ of $(u,a)$. All these computations take polynomial time. At the first position all feasible values share the empty prefix. If $S$ is empty, the answer is zero. An instance without variables contributes its constant weight.

For $y\in S$, let $w(y)=\prod_j\lambda_j(y_j)$ and let $M_j(u,a)$ be the sum of $w(y)$ over all completions of $(u,a)$. Normalize $w$ to a probability distribution on $S$. All rows of $M_j$ with a nonzero entry in column $a$ are proportional. Thus the conditional probability that variable $j$ takes value $a$ given a prefix $u$ is the same for every prefix compatible with $a$. Denote this probability by $P_j(a)$. Compute these probabilities in decreasing order of $j$. For the common prefix $u$ and completions $y^a$ of a class $A$, use
\begin{align*}
 M_j(u,a)&=\frac{w(y^a)}{\prod_{\ell>j}P_\ell(y^a_\ell)},~~
 P_j(a)=\frac{M_j(u,a)}{\sum_{b\in A}M_j(u,b)}.
\end{align*}
The first identity follows by multiplying the successive conditional probabilities along the suffix of $y^a$. The second normalizes the row indexed by $u$, whose support is exactly $A$. All divisors are positive. For any feasible $y$, the answer is $w(y)/\prod_jP_j(y_j)$. Each probability is a ratio of marginal sums. Clearing the denominators of the input entries at each site bounds the bit lengths of all such sums by a polynomial in the table lengths and $n\log |D_\Gamma|$. Reducing the fractions at each step keeps the intermediate products of at most $n$ such ratios within polynomial bit length.

\emph{Weights in $L$.} We interpolate a formal polynomial before substituting the field elements. Let $t=(t_1,\ldots,t_r)$ and $b=(b_1,\ldots,b_m)$ be the transcendence basis and the basis over $\Q(t)$ in the fixed presentation. Introduce formal variables $T=(T_1,\ldots,T_r)$ and $Y=(Y_1,\ldots,Y_m)$. Clearing denominators at variable $v$, write each weight as $P_{va}(t,b)/d_v(t)$, where $d_v(t)\ne0$ and $P_{va}(T,Y)$ has integer coefficients and is linear in the $m$ formal variables $Y$. Each table has a fixed number of entries and $r,m$ are fixed, so clearing denominators takes polynomial time.

For the set $S$ of satisfying assignments, form the polynomial
\begin{align*}
P(T,Y)=\sum_{\sigma\in S}\prod_{v=1}^{n}P_{v,\sigma_v}(T,Y).
\end{align*}
Its total degree is at most the sum of the largest local degrees. Write $\|Q\|_1$ for the sum of the absolute values of the coefficients of a polynomial $Q$. Then
\begin{align*}
\|P\|_1\le |D_\Gamma|^n\prod_v\max(1,\max_a\|P_{va}\|_1).
\end{align*}
Both the degree and the coefficient bit lengths are polynomial in the input size.

Use the integers from zero to the degree bound in each coordinate as an interpolation grid for $T,Y$. At a grid point let $c_{va}$ be the value of $P_{va}$. Some of these integers can be negative or zero. Replacing every $c_{va}$ by $c_{va}+s$ makes the partition function a polynomial in $s$ of degree at most $n$. Evaluate it at the first $n+1$ consecutive integers above $\max_{v,a}|c_{va}|$ using the positive-weight algorithm. Interpolating at $s=0$ recovers the value of $P$ at the grid point.

Since $r+m$ is fixed, the grid has polynomial size. The degree and coefficient bounds give polynomial bit lengths for all local evaluations, shifts and answers. Iterated univariate interpolation thus recovers $P$ in polynomial bit time. The desired value is $P(t,b)/\prod_v d_v(t)$.

For this last evaluation, a product of $q$ basis elements has a common denominator dividing the $q$th power of a fixed denominator of the multiplication table. Successive multiplication by the fixed matrices for the basis elements bounds the degrees and logarithms of the numerator coefficient norms by $O(q+1)$. Consequently substitution into the recovered polynomial, and division by the displayed product of denominators, also have polynomial bit cost.
\end{proof}

\paragraph{Deciding balance.}
The procedure of Cai, Chen and Lu~\cite{CCLnonnegccc,CCLnonneg} tests strong rectangularity of the support language and \emph{weak balance}, the block-rank-one condition when the column list consists of a single variable. Balance implies both conditions, since with nonnegative weights the support of a marginal is the projection of the set of feasible assignments.

Conversely, assume both conditions. Order the variables as $x,y,z$, write $y=(y_1,\ldots,y_b)$ and let $|x|$ be the length of the first list. Fix a support rectangle of a nonzero marginal $M(x,y)$. Normalize the assignment weights to obtain a probability distribution. As in Lemma~\ref{fam:fields}, weak balance implies that the conditional probability of $y_j$ given a compatible prefix $(x,y_1,\ldots,y_{j-1})$ depends only on the position and the value $y_j$. Denote it by $P_{|x|+j}(y_j)$. On the rectangle the chain rule gives
\begin{align*}
M(x,y)=\left(\sum_{y'}M(x,y')\right)\prod_{j=1}^{b}P_{|x|+j}(y_j).
\end{align*}
The two factors depend separately on $x$ and $y$. Strong rectangularity makes the rectangles disjoint in both rows and columns, so the marginal is block-rank-one.

\begin{proof}[Proof of Theorem~\ref{fam:finite} for algebraic inputs]
In Step~1, solve the real polynomial systems for the possible frame ranks and conjugation involutions. A failure gives a hard signature by Corollary~\ref{fam:single-arity}. For Step~2, use Lemma~\ref{fam:words} to select the words. A failing interaction gives hardness by Lemma~\ref{pair:matrix}. Suppose both steps succeed. We can now construct $\Gamma$ and decide balance by the preceding argument.

If $\Gamma$ is unbalanced, Theorem~\ref{thm:ccl} gives $\shP$-hardness of $\#\mathrm{CSP}(\Gamma)$. We reduce this problem to Holant. An empty relation or inconsistent sort requirements force the value to be zero. Sum out every variable with no binary occurrence. Each remaining variable has a prescribed sort, so we can drop its sort indicators.

Choose a word realizing each recorded binary support. On each nonzero block of its interaction matrix, factor $M_{ij}=r_i c_j$ using a nonzero entry as a pivot. The factors are algebraic. Applying the inverse row and column factors at the two ports realizes the support indicator. Use factor one on inactive indices. For each sort we use a cubic with the prescribed directions, obtained by the contraction in the proof of Theorem~\ref{pair:thm}. Lemma~\ref{pair:simulation} lets us insert the inverse factors and each occurrence of $\pi$ on extra ports, even if the same variable occurs twice in a relation. There are only finitely many sorts, words and weight types, so the product of the interpolation grids has polynomial size and requires only finitely many real algebraic pins.

Now suppose $\Gamma$ is balanced. Evaluate components of maximum degree at most two separately. At each vertex of degree at least three, expand the signature $H$ as a sum over states $i$, assigning initial weight $h_i$ to state $i$. Contract each maximal path of binary vertices. A path starting at a unary contributes a weight to each state at the other end. Every other path gives a matrix $M=U_H^{\mathsf T} B U_G$, possibly with both ends at the same vertex.

If $M=0$, the answer is zero. Otherwise, Lemma~\ref{fam:words} expresses $M$ as the indicator of a retained support relation times two endpoint factors. Find such a relation by checking the finite list for agreement on the active rows and columns of $M$. Compute the factors by division at one nonzero entry in each block. Absorb both factors at their endpoints, including both at the same vertex for a loop. Add the sort indicator at every vertex. Lemma~\ref{fam:fields} now applies with $\mathcal R$ consisting of the support and sort relations. The path products and local weights have polynomial bit length over the fixed extension containing the frames, as detailed in Section~\ref{sec:realweights}.
\end{proof}

\subsection{Infinite families}\label{fam:unbounded}

The finite criterion introduces a separate sort for each signature of arity at least three. Even with bounded arities, an infinite family can therefore give rise to an infinite constraint domain. We show how to label the states of all input tensors using at most $2^d-1$ representative frames and how to recover these labels directly from the tables. The construction works for arbitrary real signatures.

Discard zero signatures and scalars as before. If all remaining signatures have arity at most two, path and cycle evaluation suffices. Otherwise, assume that every signature of arity at least three is unitarily decomposable and that every direct edge between two such signatures gives a block-rank-one interaction. A failure of either condition already occurs in a finite subfamily.

\paragraph{Choosing the representatives.}
We want to label each column of a frame $U$ by a distinct column of a representative $A$ of the same rank. By the direct edge test, it will suffice to have $\det(A^*U)\ne0$. Expressing this determinant as an inner product lets us choose the representatives by linear algebra.

For each frame $U=(u_1,\ldots,u_r)$ of rank $r$, form the nonzero vector
\begin{align*}
 p_U=u_1\wedge\cdots\wedge u_r\in\bigwedge^r\C^d.
\end{align*}
Equip $\bigwedge^r\C^d$, the $r$th exterior power of $\C^d$, with the induced Hermitian inner product. For each $r$, choose frames $A$ of rank $r$ so that the vectors $p_A$ form a basis of the span of all $p_U$ of that rank. Retain the corresponding signatures as representatives, with their conjugation-compatible frames and nonzero coefficients. For every $U$ of rank $r$ there is a chosen $A$ of the same rank with
\begin{align*}
 \det(A^*U)=p_A^*p_U\ne0.
\end{align*}
Indeed, $p_U$ lies in the span of the $p_A$ and cannot be orthogonal to all of them. Since conjugation permutes the columns of $A$, the matrix $A^*U$ is a row permutation of $A^{\mathsf T}U$. The direct edge test makes $A^*U$ block-rank-one. Its invertibility then makes it monomial by the argument in Lemma~\ref{pair:lift}. The unique nonzero entry in each column of $A^*U$ labels the corresponding direction of $U$ by a distinct state of $A$. There are at most $\sum_{r=1}^d\binom dr=2^d-1$ representatives and at most $\sum_{r=1}^d r\binom dr=d2^{d-1}$ states in their disjoint union.

\paragraph{Recovering the labels from a table.}
Process the representatives in a fixed order. For an input tensor $H$ of arity $k\ge3$ and a representative $A=(a_1,\ldots,a_r)$, put $z_i=\overline{a_i}$ and $t_i=H(z_i,\ldots,z_i)$. If any $t_i=0$, skip this frame. Otherwise set
\begin{align*}
 w_i=\frac{H(z_i,\ldots,z_i,\cdot)}{t_i}
\end{align*}
using $k-1$ copies of $z_i$ in the numerator. Assign $H$ to the sort of the first representative $A$ for which
\begin{align*}
 a_j^*w_i=\delta_{ji}~~(i,j\in[r]),~~ w_i^*w_j=0~~(i\ne j),~~
 H=\sum_{i=1}^r t_i w_i^{\otimes k}.
\end{align*}
To see why some trial succeeds, write $H=\sum_i h_i u_i^{\otimes k}$ with frame $U=(u_i)_i$. Choose a representative $A$ of the same rank with $A^*U$ monomial. Relabel the columns of $U$ so that $A^*U$ is diagonal. The contractions then give
\begin{align*}
 t_i=h_i(a_i^*u_i)^k,~~ w_i=u_i/(a_i^*u_i).
\end{align*}
The coefficients $t_i$ compensate for the scaling of the recovered vectors $w_i$. Conversely, uniqueness implies that every successful trial recovers precisely the lines of $H$. Since $H$ is real, $w_{\bar i}=\overline{w_i}$ and $t_{\bar i}=\overline{t_i}$.

\paragraph{The representative criterion.}
For each ordered pair of assigned tensors, allowing the same tensor twice, let $(w_i)_i$ and $(w'_j)_j$ be their recovered directions. For every word of binary signatures from $\mathcal F$ with product $B$, including the empty word, require the interaction $(w_i^{\mathsf T}B w'_j)_{ij}$ to be block-rank-one. Record its support on the assigned sorts. Although the words and endpoints range over a possibly infinite set, their supports form a finite set of relations on the representative states. Include the sort indicators and one unary taking distinct prime values, and require the resulting language to be balanced.

\begin{lemma}\label{fam:representatives}
For any choice and ordering of the representatives, the representative criterion holds if and only if every finite subfamily of $\mathcal F$ passes the finite criterion.
\end{lemma}

\begin{proof}
The two criteria agree on decompositions and path interactions. A failure involves only one tensor or the endpoints and letters of a single word. By Lemma~\ref{fam:words} a failing word forces a failing retained word in that finite family. Rescaling and relabeling the directions preserve the tests. Henceforth assume that all these tests pass.

Two observations simplify the comparison of the balance tests. First, Lemma~\ref{fam:prime} allows us to include all nonnegative rational unary tables, including tables with zeros. We can then use the supports of \emph{all} words in a finite family. Indeed, by Lemma~\ref{fam:words} the support of any nonzero interaction $M$ agrees with a retained support on the active rows and columns of $M$. Two unary indicators impose these restrictions.

Second, we can work with variables of specified sorts. A nonempty binary relation fixes the sort at each end. Inconsistent requirements or an empty relation give the zero matrix. A variable with no binary occurrence contributes a scalar or a separate unary factor to a marginal. Adding such a factor preserves block rank one. Restricting a variable to its required sort just omits zero rows or columns, or zero summands if the variable is summed out.

Suppose the representative language is balanced. In an instance for a finite subfamily, relabel each variable by its assigned representative sort, transporting its unary table by the same bijection. Each binary support is now one of the representative relations. Distinct variables remain distinct even if they have the same new sort. On the prescribed sorts, the marginal matrices agree up to row and column permutations, so the finite subfamily passes.

Conversely, suppose every finite subfamily passes. Fix an instance on the representative sorts and a marginal of this instance. For each binary relation used, choose a word and endpoint tensors witnessing it. Take a finite subfamily containing these tensors, the letters of the words and the representative tensors. The difficulty is that different occurrences of a single variable can now require different endpoint tensors. We show how to copy one state of the representative to each of these endpoints.

For each variable of representative sort $A$, use the original sort of the tensor with frame $A$ in the finite subfamily, even if the labeling procedure assigned that tensor to an earlier representative. Consider an occurrence requiring an endpoint tensor $H$ assigned to $A$. Write $W=(w_1,\ldots,w_r)$ for the directions recovered above and $P_A$ for the permutation matrix of conjugation on $A$. Since $A^*W=I$,
\begin{align*}
 A^{\mathsf T}A=A^{\mathsf T}W=P_A,~~ P_A^2=I.
\end{align*}
The columns of the frame of $H$ agree with those of $W$ up to ordering and nonzero scalings. To copy a state, compose the support relations of two direct edges, first from $A$ to $A$ and then from $A$ to $H$. The first sends $i$ to $\bar i$, and the second sends $\bar i$ to the label of the line $\C w_i$ in sort $H$. Use a fresh intermediate variable and a fresh endpoint variable for each incidence, even when two incidences belong to the same variable. For each binary constraint, impose the support relation of its witnessing word on the two fresh endpoint variables. Give all new variables weight one and sum them out. Each original assignment has exactly one extension through the copying relations, so we recover the prescribed marginal entry by entry. The recovered marginal is block-rank-one by hypothesis.
\end{proof}

\begin{proof}[Proof of Theorem~\ref{fam:infinite} for algebraic inputs]
A failing finite subfamily gives the required witness by Theorem~\ref{fam:finite}. Otherwise Lemma~\ref{fam:representatives} gives a balanced language on the representative sorts. The algorithm for the fixed family includes this finite language and the algebraic representative frames in its description. On an input grid, it recovers the labels and coefficients of each tensor by contraction, then contracts binary paths and absorbs the row and column factors at their endpoints. The support of each path interaction is already in the representative language. Lemma~\ref{fam:fields} evaluates the resulting instance. Section~\ref{sec:realweights} gives the bit bounds, including the case of unbounded arities.
\end{proof}

\section{Arbitrary real weights}\label{sec:realweights}

We now extend the reductions from algebraic to real weights in the field model of Section~\ref{sec:model}. For planar graph homomorphisms with nonnegative weights, Liu and Meng~\cite[Section~6.1]{LiuMeng2026} transfer hardness by preserving multiplicative relations among the weights. In our setting the finite unary witness can depend on the choice of algebraic tables. We preserve all polynomial relations over the real algebraic numbers so that the specialization fixes the entries of any such witness.

To ensure that the specialized tables still fail the criterion, we first show that the rejection set is semialgebraic over $\Q$, that is, definable by a Boolean combination of polynomial sign conditions with rational coefficients.

\paragraph{Recognizing a finite family.}
Fix the domain size and the number and arities of the signatures. Our presentation supports field operations and equality tests. To check Hermitian orthogonality using these operations, we express the criterion of Section~\ref{sec:family-criterion} by polynomial equations and inequations over $\Q$ with complex auxiliary variables. For a nonzero real tensor $H$ of order $k\ge3$, consider each $r\in[d]$ and seek independent vectors $v_i$ and nonzero coefficients $c_i$ such that
\begin{align*}
 H=\sum_{i=1}^r c_i v_i^{\otimes k},~~ X=(v_1,\ldots,v_r),~~
 X^{\mathsf T} X\text{ is monomial}.
\end{align*}
A conjugation-compatible unitary frame satisfies these conditions. Conversely, the lines of a decomposition with linearly independent directions are unique by Section~\ref{sec:compat}. As $H$ is real, each $\bar v_i$ is proportional to some $v_j$. Then $v_j^{\mathsf T}v_i\ne0$ because $\bar v_i^{\mathsf T}v_i>0$. The monomial condition forces every other entry in row $j$ of $X^{\mathsf T}X$ to vanish. Thus $v_i^*v_\ell=0$ for $\ell\ne i$, and normalizing the columns gives a unitary decomposition.

Using the unnormalized columns only permutes and scales rows and columns of the interaction matrices. Such changes preserve the ranks and relabel the supports. The choice of distinct primes is immaterial by Lemma~\ref{fam:prime}. The word search has bounded length and branches only on rank tests. Enumerate its branches and the possible interaction supports, retaining the patterns for which the resulting rational-valued language is balanced. Since minors determine ranks, acceptance is a finite disjunction of systems of polynomial equations and inequations.

In each system replace every inequation $p\ne0$ by $pz=1$ with a fresh variable $z$. By the Nullstellensatz the system has a solution over the algebraic closure of the presented coefficient field precisely when the ideal generated by the equations is proper. A Gr\"obner basis computation decides this condition using only field operations and equality tests. After separating real and imaginary parts, we apply quantifier elimination for real closed fields~\cite[Theorem~2.77]{BPR2006}. Both the acceptance and rejection sets of real tables are therefore semialgebraic over $\Q$.

\Needspace{10\baselineskip}
\paragraph{Preserving polynomial relations.}
Fix the signature arities. Let $x\in\R^s$ list the $s$ table entries, and write $\R_{\mathrm{alg}}$ for the field of real algebraic numbers.

\begin{lemma}[Hardness for real weights by specialization]\label{real:specialize}
Let $S\subseteq\R^s$ be semialgebraic over $\R_{\mathrm{alg}}$. Suppose that for each $b\in S$ with real algebraic coordinates, the Holant problem for the list at $b$ is $\shP$-hard with some finite set of real algebraic unaries. Then for each fixed $x\in S$, exact evaluation at $x$ is $\shP$-hard with a finite set of real algebraic unaries in the prescribed symbolic field presentation. If the algebraic reductions use planar graphs, the conclusion holds on planar graphs as well.
\end{lemma}

\begin{proof}
\emph{Choosing the algebraic point.} Let $I$ be the ideal of polynomials vanishing at $x$ in $\R_{\mathrm{alg}}[X_1,\ldots,X_s]$. By the Hilbert basis theorem, choose generators $g_1,\ldots,g_h$ of $I$. The conditions $b\in S$ and $g_j(b)=0$ for all $j$ have a real solution, namely $x$. By the transfer principle~\cite[Theorem~2.80]{BPR2006}, they have a solution $b\in\R_{\mathrm{alg}}^s$. Evaluation at $b$ therefore gives a ring homomorphism
\begin{align*}
 \R_{\mathrm{alg}}[x]\longrightarrow\R_{\mathrm{alg}},~~ x_i\longmapsto b_i,
\end{align*}
fixing the real algebraic numbers. Now choose a finite set of real algebraic unaries witnessing hardness at $b$. The homomorphism fixes the tuple $u$ of their entries. The point $b$ and the pins are fixed throughout the reduction.

\emph{Recovering the specialized value.} On an instance with $n$ vertices over the signatures at $b$ and these pins, query the same graph with each table at $b$ replaced by its corresponding table at $x$. At $y=(x,u)$ the oracle returns the value $z$ of an integer polynomial of degree at most $n$. To recover the partition function at $y'=(b,u)$, it suffices to find any polynomial over $\Q$ of degree at most $n$ with value $z$ at $y$. List the monomials $y^\alpha$ indexed by nonnegative integer vectors $\alpha$ with $|\alpha|=\sum_i\alpha_i\le n$. Their number is polynomial in $n$ since the tuple is fixed. We seek rational coefficients $c_\alpha$ satisfying
\begin{align*}
 z=\sum_{|\alpha|\le n}c_\alpha y^\alpha.
\end{align*}
The expansion over edge assignments gives one solution. Every solution yields the same value $\sum_\alpha c_\alpha (y')^\alpha$, since the specialization fixes the coefficients and sends $y$ to $y'$.

We find one such coefficient vector by rational linear algebra. In the fixed presentation of a field containing $y$, let $T_1,\ldots,T_r$ be the transcendence basis and take $1$ as the first basis element over $\Q(T_1,\ldots,T_r)$. Multiplication by each entry of $y$ has a fixed rational-function matrix. Choose one nonzero $D\in\mathbb Z[T_1,\ldots,T_r]$ clearing the denominators of these matrices. The coordinates of $D^n y^\alpha$ are integer polynomials of degree $O(n)$ and coefficient bit length $O(n+1)$. Indeed, each product uses at most $n$ of the fixed matrices obtained by clearing denominators, with the remaining factors equal to $D$, so the sum of absolute coefficients grows at most exponentially. The same bounds hold for $D^n z$ since the arities are fixed and there are at most exponentially many assignments.

In a fixed number of variables, reducing dense polynomial fractions by their greatest common divisor takes polynomial bit time~\cite[p.~475]{Kaltofen1985}. The bounds just obtained therefore give polynomial length for the reduced oracle answer. Multiply its coordinates by $D^n$ and perform exact division to recover the polynomial coordinates of $D^n z$. Equating coefficients in the algebraically independent $T_i$ gives a rational linear system of polynomial size and bit length. Gaussian elimination gives a solution of polynomial bit length, and evaluation at $y'$ takes polynomial time in a fixed number field.

We thus specialize a polynomial in the table entries. The rational functions in the field presentation serve only to find this polynomial, so a pole in a coordinate expression does not affect the specialization. The oracle query preserves the graph and hence planarity.
\end{proof}

Apply Lemma~\ref{real:specialize} to the rejection set of the finite criterion. The algebraic case of Theorem~\ref{fam:finite} supplies the required witnesses. The same argument applies to Corollary~\ref{fam:single-arity} and Theorem~\ref{pair:thm}, using just the decomposition tests and, for the pair, the direct edge test. For Theorem~\ref{thm:main} the rejection set is given by the failure of the matrix identities in Appendix~\ref{app:recognition}. The algebraic reductions in this case are planar, so the lemma gives planar hardness with a fixed finite set of real algebraic unaries.

For an arbitrary family, Lemma~\ref{fam:representatives} shows that failure of the representative criterion is witnessed by a finite subfamily failing the finite criterion. Applying the finite result to this subfamily proves the hard direction of Theorem~\ref{fam:infinite}.

\paragraph{Evaluating the tractable families.}
Lemma~\ref{fam:fields} handles the resulting constraint instances. It remains to bound the bit cost of constructing those instances and converting the answer back to the input field.

Fix the input field $K$. For a finite family choose its conjugation-compatible frames. For an infinite family fix the representative frames of Section~\ref{fam:unbounded} and their finite language of support relations. Adjoin the entries of the chosen frames and their conjugates to $K$, obtaining a fixed finitely generated field $L\subseteq\C$.

In the finite case, the coefficient of $u_i^{\otimes k}$ is $h_i=H(\overline{u_i},\ldots,\overline{u_i})$ by orthonormality. Thus the coefficients lie in $L$. In the infinite case, the contractions and reconstruction tests of Section~\ref{fam:unbounded} also take place over $L$. Since the input tables are real, conjugating the frame columns gives the conjugates of the contractions.

For an order-$k$ symmetric table, contraction against copies of a fixed vector is a sum of at most $\binom{k+d-1}{d-1}$ terms with multinomial coefficients bounded by $d^k$. Writing the input entries over a common denominator and applying the product bounds of Lemma~\ref{fam:fields} gives polynomial bit lengths. Each normalization requires a fixed number of field divisions. Raising the resulting entries to powers at most $k$ increases the degrees and logarithmic coefficient bounds by at most a polynomial factor in $k$. For $d\ge2$ the table length is at least $k+1$, so recovering the labels and checking the reconstructed tensor take polynomial bit time.

For a binary path of length $\ell$, clear denominators in its local matrices and in the fixed multiplication table. Each entry of the path product is a sum of at most $d^\ell$ products. Its numerator degree is bounded by the sum of the local degrees plus $O(\ell)$. The logarithm of its coefficient norm is bounded by the sum of the corresponding local bounds plus $O(\ell)$, accounting for the summands and the fixed multiplication table. The same estimates apply to products of unary factors at an endpoint. Computing the factors in each block takes a bounded number of field operations. Division amounts to inverting a matrix of fixed size over the rational function field, so the reduction to Lemma~\ref{fam:fields} has polynomial bit cost.

To return the answer in the prescribed coordinates of $K$, we use coefficient comparison as in Liu and Meng~\cite[Section~6.1]{LiuMeng2026}. Let $t$ be the given transcendence basis of $K$ and $b_1,\ldots,b_m$ its basis over $\Q(t)$. Choose a transcendence basis $z$ of $L$ over $K$ and a basis $c_1=1,c_2,\ldots,c_h$ of $L$ over $K(z)$. The $b_i$ remain linearly independent over $\Q(t,z)$. Indeed, clearing denominators in a dependence and comparing coefficients of the monomials in $z$ gives relations over $\Q(t)$, since $z$ is algebraically independent over $K$. Thus the products $b_i c_j$ form a basis of $L$ over $\Q(t,z)$. We use this fixed basis throughout.

The partition function belongs to $K$ because it is a sum of products of input entries. Only the coefficients of $b_i c_1$ can therefore be nonzero, and each belongs to $\Q(t)$. Given such a coefficient as $p(t,z)/q(t,z)$, choose a monomial in $z$ with nonzero coefficient in $q$. The ratio of the corresponding coefficients of $p$ and $q$ is the required element of $\Q(t)$. Reducing these fractions gives the prescribed output even when some representative columns are transcendental over $K$.

These bounds prove tractability in Theorems~\ref{fam:finite} and~\ref{fam:infinite}. The direct algorithms for a single cubic and for a pair use the same operations on fixed frames and input factors. The bounds therefore complete the proofs of Theorems~\ref{thm:main} and~\ref{pair:thm} and Corollary~\ref{fam:single-arity} for real weights.

\paragraph{Arithmetic complexity.}
We can also count arithmetic operations when the entries of an instance are supplied as individual exact reals. Use the same fixed representative frames and support tests. After contracting the binary paths, absorb all endpoint factors into a single unary table at each variable. For each entry $w=a+ib$ of such a table, with $a,b\in\R$, set
\begin{align*}
q_w(s)=a+sb+(1+s^2)(1+a^2+b^2).
\end{align*}
Then $q_w(i)=w$. For real $s$, Cauchy's inequality bounds $|a+sb|$ by $\sqrt{(1+s^2)(a^2+b^2)}$, so $q_w(s)>0$. If the resulting CSP has $n$ variables, the polynomial identities in Lemma~\ref{fam:prime} justify the marginal recursion of Lemma~\ref{fam:fields} for these positive weights at every real $s$. Interpolate the resulting partition function, a polynomial of degree at most $2n$, at $s=0,1,\ldots,2n$ and evaluate it at $i$. This gives a polynomial bound on exact arithmetic operations and zero tests with the fixed real and imaginary parts of the representatives available as constants. The bit bounds and the specialization reduction above use the specified symbolic output.

\section{Conclusion and future directions}

We have proved a $\Hol$ dichotomy for real-valued symmetric signatures of arbitrary arities on every fixed finite domain. Given unitary decompositions of the signatures of arity at least three, the criterion asks whether each path interaction has block rank one and whether the resulting support relations are jointly balanced. A natural next step is to extend the complex-valued dichotomy of Cai and Ihm~\cite{CIcomplex} from three colors to larger domains. For a real ternary signature with an injective slice map, Lemma~\ref{lem:positive} gives an invertible four-cycle matrix even when every slice is singular. Over $\C$, the terms in the sum of squares for $z^{\mathsf T}K(u,u)z$ can cancel. When every slice of a complex symmetric ternary signature is singular, under what conditions is $K(u,v)$ invertible for some choice of pins $u,v$?

\bibliographystyle{plain}
\bibliography{ref}

\clearpage
\appendix

\section{Recognizing the tractable cubics}
\label{app:recognition}

Boralevi et al.~\cite{BDHR} characterize unitary decomposability of symmetric cubics by identities for the associated multiplication. For real tensors and real vectors, their first semi-associativity identity takes the form $A_xA_yA_z=A_zA_yA_x$. Taking $z=y$ gives $[A_x,A_y^2]=0$.

For real cubics, pairwise commutation of the squared slices already suffices. We recover the line and plane blocks of~\eqref{eq:tractable-class} from the common eigenspaces of these squares.

\begin{theorem}[Recognition in every real dimension]
\label{thm:recognition}
For a real symmetric trilinear form $F$ on $V$, the following conditions are equivalent.
\begin{enumerate}
\item $F\in\mathcal C_d$.
\item $[A_x^2,A_y^2]=0$ for every $x,y\in V$.
\item $[A_x,A_y^2]=0$ for every $x,y\in V$.
\end{enumerate}
\end{theorem}

\begin{proof}
First suppose that $F\in\mathcal C_d$. All slices preserve its orthogonal blocks. On a line their restrictions are scalar, while the slice on a harmonic plane with cubic $b(s^3-3st^2)$ has the form
\begin{align*}
L_{(s,t)}=b\begin{pmatrix}s&-t\\-t&-s\end{pmatrix},~~
L_{(s,t)}^2=b^2(s^2+t^2)I_2.
\end{align*}
Thus $A_y^2$ is scalar on each block and commutes with every $A_x$, proving $(1)\Rightarrow(3)$. The implication $(3)\Rightarrow(2)$ follows from
\begin{align*}
[A_x^2,A_y^2]&=A_x[A_x,A_y^2]+[A_x,A_y^2]A_x.
\end{align*}

For $(2)\Rightarrow(1)$, we first show that the slices preserve the common eigenspaces of their squares. We then determine the dimension and the cubic on each nonzero summand.

Assume that the real symmetric matrices $A_x^2$ commute pairwise and choose an orthonormal basis in which they are all diagonal. Each diagonal entry is a quadratic form in $x$. Let $q_1,\ldots,q_r$ be the distinct forms and let $W_\alpha$ be the span of the basis vectors with diagonal entry $q_\alpha$. Then
\begin{align*}
V=\bigoplus_{\alpha=1}^r W_\alpha,~~
A_x^2|_{W_\alpha}=q_\alpha(x)I_{W_\alpha}
~~(x\in V).
\end{align*}
Since $\prod_{\alpha<\beta}(q_\alpha-q_\beta)$ is a nonzero polynomial, the values $q_1(x),\ldots,q_r(x)$ are pairwise distinct on a dense set. For each such $x$, the spaces $W_\alpha$ are precisely the eigenspaces of $A_x^2$. Since $A_x$ commutes with its square, it preserves each $W_\alpha$. Let $P_\alpha$ be the orthogonal projection onto $W_\alpha$. For $\beta\ne\alpha$ the block $P_\beta A_xP_\alpha$ is linear in $x$ and vanishes on this dense set, hence vanishes identically.

By Lemma~\ref{lem:orthogonal-split}, $F$ is the orthogonal direct sum of its restrictions to the $W_\alpha$. In particular,
\begin{align*}
A_x|_{W_\alpha}=A_{P_\alpha x}|_{W_\alpha},~~
q_\alpha(x)=q_\alpha(P_\alpha x).
\end{align*}
If $q_\alpha$ is identically zero, then $\|A_xw\|^2=\langle w,A_x^2w\rangle=0$ for all $x\in V$ and $w\in W_\alpha$, so this summand is zero.

Fix a summand $W=W_\alpha$ with $q_\alpha\ne0$. For $x\in W$ write $L_x=A_x|_W$ and $q=q_\alpha|_W$. Then $L_x^2=q(x)I_W$, where $q$ is nonnegative and not identically zero. The symmetry $L_xy=L_yx$ determines $q$ up to a scalar. Indeed, for $x,y\in W$,
\begin{align*}
q(x)\|y\|^2
&=\|L_xy\|^2
=\|L_yx\|^2
=q(y)\|x\|^2.
\end{align*}
Choose $y$ with $q(y)>0$. Then $q(x)=c\|x\|^2$ for every $x$, where $c=q(y)/\|y\|^2>0$. Rescale the summand by $c^{-1/2}$ and continue to write $L_x$ for its slices. We obtain
\begin{align*}
L_x^2=\|x\|^2I_W,~~
L_xL_y+L_yL_x=2\langle x,y\rangle I_W.
\end{align*}
The second identity is the polarization of the first.

Let $p_W$ be the cubic of the normalized summand. Since $p_W$ is nonzero and odd, its maximum on the unit sphere is positive. Choose a unit vector $e$ attaining this maximum. The Lagrange multiplier condition gives $L_ee=p_W(e)e$. Moreover,
\begin{align*}
\|L_ee\|^2&=\langle e,L_e^2e\rangle=1.
\end{align*}
Hence $p_W(e)=1$ and $L_ee=e$. For $y\in W$ with $y\perp e$, apply the polarized identity for $e,y$ to $e$. Using $L_ye=L_ey$, we obtain
\begin{align*}
0&=L_eL_ye+L_yL_ee
=L_e^2y+L_ey
=y+L_ey.
\end{align*}
Thus the $+1$ eigenspace of $L_e$ is exactly $\R e$, and its $-1$ eigenspace is the orthogonal complement $e^\perp$ of $e$ in $W$.

If $e^\perp$ contains a nonzero vector $y$, then $L_y$ is invertible since $L_y^2=\|y\|^2I_W$. The operator $L_y$ anticommutes with $L_e$ and hence maps the $+1$ eigenspace isomorphically onto the $-1$ eigenspace. Since the first eigenspace is one-dimensional, $\dim e^\perp=1$ and $\dim W=2$. If $e^\perp=\{0\}$, then $\dim W=1$.

A one-dimensional normalized summand has cubic $t^3$. In dimension two, choose a unit vector $v\perp e$. Since $L_ve=L_ev=-v$, self-adjointness and $L_v^2=I_W$ give
\begin{align*}
\langle L_vv,e\rangle=\langle v,L_ve\rangle=-1,~~
\|L_vv\|^2=\langle v,L_v^2v\rangle=1.
\end{align*}
Therefore $L_vv=-e$. These multiplication rules give
\begin{align*}
p_W(se+tv)&=s^3-3st^2.
\end{align*}
Restoring the positive scale $c^{1/2}$ produces a block of one of the required forms. Together with the zero summands, the resulting orthogonal decomposition proves $F\in\mathcal C_d$.
\end{proof}

Condition~(3) of Theorem~\ref{thm:recognition} yields a finite test by comparing the coefficients of $x_\ell y_i y_j$.

\begin{corollary}[Finite coefficient test]
\label{cor:recognition-finite}
In terms of the coordinate slices $A_i$, define
\begin{align*}
Q_{ii}=A_i^2~~(1\le i\le d),~~
Q_{ij}=A_iA_j+A_jA_i~~(1\le i<j\le d).
\end{align*}
Then $F\in\mathcal C_d$ if and only if
\begin{align*}
[A_\ell,Q_{ij}]&=0
~~(1\le\ell\le d,\ 1\le i\le j\le d).
\end{align*}
Thus recognition is reduced to $d\binom{d+1}{2}$ matrix identities, whose scalar entries are cubic polynomials in the coefficients of $F$.
\end{corollary}

\begin{proof}
For $x=\sum_\ell x_\ell e_\ell$ and $y=\sum_i y_i e_i$, linearity of the slices gives
\begin{align*}
A_y^2
&=\sum_i y_i^2Q_{ii}+\sum_{i<j}y_iy_jQ_{ij},\\
[A_x,A_y^2]
&=\sum_{\ell,i}x_\ell y_i^2[A_\ell,Q_{ii}]
+\sum_{\ell,\,i<j}x_\ell y_iy_j[A_\ell,Q_{ij}].
\end{align*}
The monomials in the second identity are distinct. Equating their coefficients to zero gives the stated test by Theorem~\ref{thm:recognition}. Each entry is cubic in the coefficients of $F$, so the test takes polynomial bit time over any fixed presented field.
\end{proof}

\Needspace{11\baselineskip}
\section{Four-color instances of the family criterion}\label{app:four-examples}

We first apply Theorem~\ref{pair:thm} to several pairs on four colors. Two examples then illustrate how a family can be hard even when each pair is tractable. We use the domain $[4]$ and retain the notation $W=U_F^{\mathsf T}U_G$ for the interaction of two frames.

\paragraph{Three-way equality and a second cubic.}
Let $E=\sum_{s=1}^4 e_s^{\otimes3}$ be ternary equality. Taking $U_E=I_4$ gives $W=U_G$ for any unitarily decomposable real cubic $G$. If the pair passes the test, each support block contains just one column, since distinct columns of $U_G$ are orthogonal. The column supports are therefore disjoint. Conjugation preserves each support, so each line has a real representative. Conversely, any sum of real cubes on disjoint coordinate supports passes the test with $E$.

Equivalently, the pair passes exactly when all four slices $G(e_s,\cdot,\cdot)$ have rank at most one. To prove sufficiency directly, write each nonzero slice as $c_s w_s w_s^{\mathsf T}$ with $c_s\ne0$ and $w_s$ real. If $(w_s)_t\ne0$, the nonzero fiber $G(e_s,e_t,\cdot)$ is proportional to $w_s$ and, by symmetry, to $w_t$. In particular, $(w_t)_s\ne0$, so proportionality implies $(w_s)_s\ne0$. All indices in the support of $w_s$ therefore have proportional directions. Distinct supports are disjoint. Within each support block the tensor is a vector times the square of a fixed direction. Symmetry makes it a scalar multiple of the cube of that direction. The converse follows by taking the slices of such a sum. The slice test extends the equality case on three colors due to Cai and Ihm~\cite{CaiIhm2025}.

\paragraph{One harmonic plane and two real lines.}
Suppose $F$ has one nonzero harmonic block on $P$ and two nonzero line blocks on $P^\perp$. Its four directions form a unitary basis. If $G$ is a unitarily decomposable real cubic, the columns of $W$ are orthonormal. Hence the pair passes the test exactly when each of the four rows of $W$ has at most one nonzero entry. For each block of $F$, at most one real direction of $G$ can have a nonzero projection onto the block. Indeed, the two conjugate rows on $P$ have identical supports on real directions. If a compatible $G$ has a conjugate pair, both real lines of $F$ must be orthogonal to that pair. A real line with nonzero projection onto one member would have nonzero projection onto both. Hence the harmonic plane of $G$ is $P$. Any remaining directions of $G$ lie in $P^\perp$ and must have disjoint supports on the two line coordinates.

\paragraph{Two harmonic planes.}
Suppose $F$ and $G$ are nonzero harmonic cubics supported on real planes $P$ and $Q$. Let $c_1\ge c_2\ge0$ be the two singular values of the orthogonal projection from $Q$ to $P$. Choose orthonormal bases $p_1,p_2$ of $P$ and $q_1,q_2$ of $Q$ with $p_i^{\mathsf T}q_j=c_i\delta_{ij}$. Use the conjugate directions $(p_1\pm i p_2)/\sqrt{2}$ and $(q_1\pm i q_2)/\sqrt{2}$. Up to the ordering and phases of the directions,
\begin{align*}
 W=\frac12\begin{pmatrix}c_1-c_2&c_1+c_2\\ c_1+c_2&c_1-c_2\end{pmatrix}.
\end{align*}
The pair is tractable if $c_2=0$ or $c_1=c_2$. In the first case, $W$ has rank at most one. In the second, $W$ is supported on a matching or is zero. If $0<c_2<c_1$, then $W$ has full support and determinant $-c_1c_2\ne0$, so the pair is hard. The hard case includes pairs of planes that together span all four dimensions.

\paragraph{A hard interaction from two binary signatures.}
Index the four colors by $00,01,10,11$ in this order and write $e_{ab}=e_{2a+b+1}$ for $a,b\in\{0,1\}$. Let $A$ be block diagonal with two $2\times2$ all-ones blocks, and let $B=v_0 v_0^{\mathsf T}+v_1 v_1^{\mathsf T}$ with $v_0=(1,0,1,0)^{\mathsf T}$ and $v_1=(0,1,0,2)^{\mathsf T}$. Every positive power of $A$ has one rank-one block for each first bit, and every positive power of $B$ has one for each second bit.

Consider ternary equality $E$ together with either generator. Evaluate components of maximum degree at most two separately. Contract the maximal binary paths and absorb those ending in a unary into the endpoint weights. Merge equality vertices connected by direct edges. Each remaining interaction requires agreement on the same bit and factors at its two ends within each block. Fix that bit in each connected component and sum the other bit independently at each merged vertex. The resulting algorithm runs in polynomial time for either pair. Instances using only $A,B$ and unaries consist of paths and cycles.

With both generators present, the product $AB$ is positive and its submatrix on rows $00,10$ and columns $00,01$ has determinant
\begin{align*}
\det\begin{pmatrix}1&1\\1&2\end{pmatrix}=1.
\end{align*}
Lemma~\ref{pair:matrix} now gives hardness for $\{E,A,B\}$, although all three pairs are tractable.

\paragraph{A hard triple of ternary signatures.}
Return to the three signatures $E,G,H$ from the introduction. The directions for $G$ are the two row indicators $e_{a0}+e_{a1}$ up to normalization. Those for $H$ are the two column indicators $e_{0b}+e_{1b}$. Pairing $E$ with either signature reads the corresponding bit, and the row and column indicators have dot product one for all $a,b$. Theorem~\ref{pair:thm} thus gives tractability for each pair. To test balance of the joint language, give a variable of sort $E$ the unary weight $\pi$, impose both coordinate predicates and sum out that variable. The resulting two-by-two matrix lists the four prime weights of the $E$ states in bit-pair order. It has full support and nonzero determinant. Choosing primes $2,3,5,7$ in row order gives determinant $-1$.

We give a direct reduction using just the unary $(1,1,1,0)$. Given a bipartite graph, replace each left vertex of positive degree $k$ by a cycle of $k$ copies of $G$, each with one free port. Use the same construction with $H$ at each right vertex of positive degree. A cycle of length one is a loop and a cycle of length two has parallel edges. For each original edge join its two ports to one $E$ vertex and attach the unary to its third leg. The first bit is constant on each left cycle and the second bit on each right cycle. The unary forbids exactly the choice $(1,1)$ on an edge.

The vertices whose chosen bit is one form an independent set on the nonisolated vertices, and each such set determines the chosen bits. Each cycle edge allows two choices for its unused bit. If the construction has $m$ cycle edges and the input has $s$ isolated vertices, multiplying the Holant value by $2^{s-m}$ gives the number of independent sets of the input.

To see why counting these independent sets is hard, take disjoint copies of $\{0,1\}$ as the left and right sorts. The binary relation from the left sort to the right sort forbidding $(1,1)$ has active submatrix $\left(\begin{smallmatrix}1&1\\1&0\end{smallmatrix}\right)$. Its support is connected and its rank is two. Theorem~\ref{thm:ccl} thus gives $\shP$-hardness. After checking sort consistency and summing out isolated variables, the constraints form a bipartite graph whose independent sets are precisely the satisfying assignments. The reduction therefore proves hardness of the triple with the single fixed unary $(1,1,1,0)$.

We can also keep the same support relations and choose rational weights that realize a hard binary interaction directly. Set $M=\left(\begin{smallmatrix}1&1\\1&2\end{smallmatrix}\right)$. Let $g_a$ be supported on row $a$ with value $M_{ab}$ at $(a,b)$ and let $h_b$ be supported on column $b$ with value $1/M_{ab}$ there. Replace $G,H$ by $\sum_a g_a^{\otimes3}$ and $\sum_b h_b^{\otimes3}$, respectively. Each pair remains tractable, since $g_a^{\mathsf T} h_b=1$ for all $a,b$ and their supports against $E$ are unchanged. Connect two legs of $E$ to copies of the same row index $a$ and its third leg to a column index $b$. Use Lemma~\ref{pair:simulation} to multiply each unit vector at a port by the norm of the corresponding $g_a$ or $h_b$. The resulting interaction is
\begin{align*}
 \sum_s g_a(s)^2 h_b(s)=M_{ab}.
\end{align*}
Taking two copies of $MM^{\mathsf T}$ in parallel as in Lemma~\ref{pair:matrix} gives the entrywise square $\left(\begin{smallmatrix}4&9\\9&25\end{smallmatrix}\right)$ of determinant $19$.

\Needspace{21\baselineskip}
\subsection{A tensor with no slice of rank three}\label{app:rankthree}

A chain of two slices can realize a projection even when no single slice has rank three. Consider the tensor in Liu's thesis~\cite[Section~4.3, p.~79]{LiuThesis}. Its four coordinate slices $A,B,C,D$, in order, are
\begin{align*}
 &A=\begin{pmatrix}0&1/2&1&1\\1/2&0&0&0\\1&0&0&0\\1&0&0&0\end{pmatrix},~~
 B=\operatorname{diag}(1/2,-1/8,1,1),\\
 &C=\begin{pmatrix}1&0&0&0\\0&0&1&0\\0&1&5&1\\0&0&1&1\end{pmatrix},~~
 D=\begin{pmatrix}1&0&0&0\\0&0&0&1\\0&0&1&1\\0&1&1&5\end{pmatrix}.
\end{align*}
For real $x,y,z,w$, their linear combination has determinant
\begin{align*}
 \det(xA+yB+zC+wD)=-\frac{(2w+y+2z)^4}{16}.
\end{align*}
On the singular hyperplane $y=-2w-2z$, set
\begin{align*}
 r&=(0,1/2,1,1)^{\mathsf T},\\
 u&=(x,(w+z)/4,(3z-w)/2,(3w-z)/2)^{\mathsf T}.
\end{align*}
Substitution gives $xA+yB+zC+wD=ru^{\mathsf T}+ur^{\mathsf T}$, which has rank at most two. Thus no slice has rank three.

The square of $A$ nevertheless yields a projection. Let
\begin{align*}
 v=(0,1/3,2/3,2/3)^{\mathsf T},~~ W=\Span\{e_1,v\}.
\end{align*}
The vectors $e_1,v$ are orthonormal, and $A^2=(9/4)P_W$ for the orthogonal projection $P_W$ onto $W$. Pin two copies of the tensor by $e_1$ and $(4/9)e_1$, respectively. Joining the resulting binary signatures in a chain realizes $P_W$. Inserting this chain on every edge between ternary vertices and embedding the Boolean unaries in $W$ gives the restriction to $W$. In the basis $e_1,v$, its signature is $[0,a,0,b]$ with $a=3/2$ and $b=45/8$. Its coordinate slices are
\begin{align*}
 L_1=\begin{pmatrix}0&a\\a&0\end{pmatrix},~~ L_2=\operatorname{diag}(a,b).
\end{align*}
The upper-right entry of $[L_1,L_2^2]$ is $a(b^2-a^2)\ne0$. By Theorems~\ref{thm:recognition} and~\ref{thm:main}, the restriction is hard for a fixed finite set of real algebraic unaries. The projection gadget lifts this witness to the original signature.

\end{document}